\documentclass[a4paper,fleqn]{cas-dc}

\usepackage[numbers]{natbib}
\usepackage{booktabs}
\usepackage{caption}
\usepackage{subcaption}
\usepackage{changepage}
\usepackage[ruled,vlined,linesnumbered]{algorithm2e}

\usepackage{xcolor}
\usepackage{amsthm}

\theoremstyle{plain}
\newtheorem{proposition}{Proposition}

\theoremstyle{remark}
\newtheorem{remark}{Remark}

\begin{document}
\let\WriteBookmarks\relax
\def\floatpagepagefraction{1}
\def\textpagefraction{.001}
\shorttitle{}
\shortauthors{Do Hai Son et~al.}

\title [mode = title]{Parallelizable Multi-View Generalized Labeled Multi-Bernoulli Filter}

\author[1]{Do Hai Son\corref{cor1}}
\ead{haison.do@postgrad.curtin.edu.au}

\author[1]{Tran Thien Dat Nguyen}
\ead{t.nguyen1@curtin.edu.au}

\author[1]{Hoa Van Nguyen}
\ead{hoa.v.nguyen@curtin.edu.au}

\author[1]{Ba Tuong Vo}
\ead{ba-tuong.vo@curtin.edu.au}

\author[1]{Ba-Ngu Vo}
\ead{ba-ngu.vo@curtin.edu.au}

\affiliation[1]{organization={School of Electrical Engineering, Computing and Mathematical Sciences, Curtin University},
                postcode={6102}, 
                state={WA},
                country={Australia}}


\tnotetext[1]{This research was partially supported by the Office of Naval Research Global N629092512046 and the ARC Future Fellowship FT210100506.}
  
\let\printorcid\relax

\begin{abstract}
This paper proposes a parallelizable multi-view (MV) multi-object tracking (MOT) solution via the generalized labeled multi-Bernoulli (GLMB) filter, which provides a principled Bayesian framework for fusing observations across camera views while explicitly accounting for uncertainty in the number of objects, false positives/negatives, and data association. The key computational challenge arises from MV data association uncertainty, which requires solving an NP-hard multi-dimensional assignment problem (MDAP). The proposed approach exploits the fact that observations across cameras are coupled only through object existence, enabling the MDAP to be decomposed into independent per-camera assignment problems conditioned on sampled object existence. Each per-camera problem is solved by a dual exploitation-exploration sampler, where exploitation generates significant assignment solutions while exploration promotes diversity. Experiments on public MV-MOT benchmarks demonstrate that the proposed MV-MOT filter improves both tracking accuracy and computational efficiency relative to existing GLMB-based methods, while naturally supporting dynamic camera re-configuration. Further experiments with a state-of-the-art 3D detector show competitive performance with recent deep-learning approaches. The implementation code and tracking demonstrations are available at \url{https://dohaison.github.io/PMV_GLMB}.
\end{abstract}


\maketitle

\section{Introduction}

Multi-view (MV) multi-object tracking (MOT) plays a central role in a wide range of real-world systems such as remote sensing~\cite{feng2024security}, wildlife observation~\cite{naik2024bucktales}, autonomous driving~\cite{pang2023standing}, surveillance~\cite{Linh2024}, among others~\cite{Wenhan2021, shi2025radar}. Although unknown object entry and exit times, high object density, and severe occlusions are challenges shared with single-view MOT, the defining difficulty of MV-MOT lies in the fusion of observations across camera views in the presence of uncertainty in cross-view data association. Effective MV fusion therefore requires reasoning over multiple competing association assignments, which generalizes the two-dimensional assignment problem of single-view MOT to an NP-hard multi-dimensional assignment problem~(MDAP).

Following the computer vision terminology~\cite{Wenhan2021, Guochen2025}, MV-MOT algorithms can be broadly categorized into joint detection-and-tracking and track-by-detection approaches. Joint detection-and-tracking methods integrate perception and tracking within a single learning framework and have demonstrated excellent performance~\cite{Teepe2024a,Teepe2024b}, but typically require large amounts of labeled 3D training data and exhibit limited adaptability to unseen camera configurations~\cite{Guochen2025}. Track-by-detection approaches separate detection from tracking, offering greater modularity and flexibility. Within this paradigm, learning-based trackers~\cite{Cheng2023,Engilberge2023} achieve remarkable accuracy but remain dependent on scene-specific training, which restricts deployment in environments differing from the trained conditions. These limitations motivate model-based approaches that can operate across changing camera networks and environments without retraining while explicitly accounting
for uncertainty in the tracking process.

\begin{figure*}
    \centering
    \includegraphics[width=\linewidth]{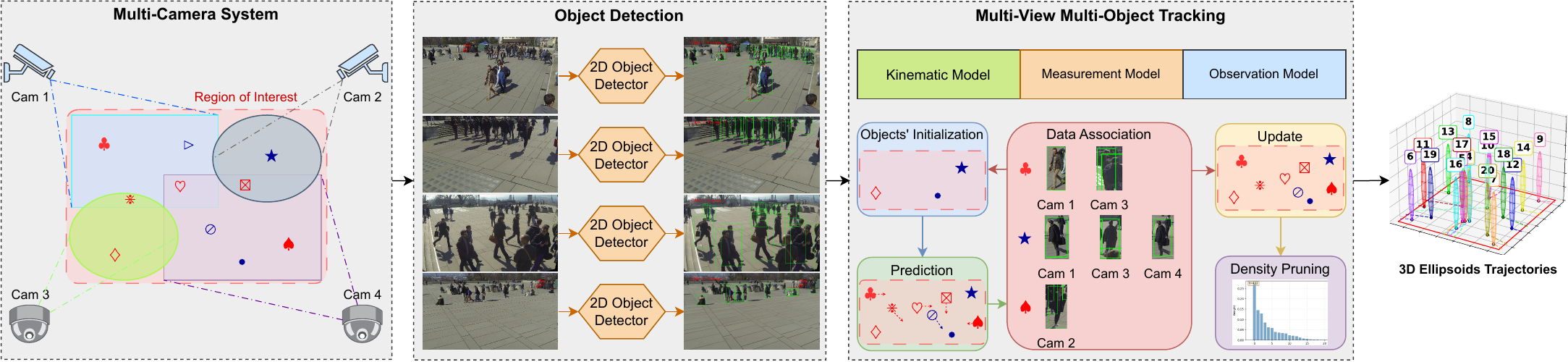}
    \caption{System model for multi-view multi-object tracking via LRFS-based filters with 2D detectors.}
    \label{fig:system_model}
\end{figure*}

Unlike learning-based approaches, the labeled random finite set (LRFS) framework performs multi-view fusion through Bayesian inference rather than scene-specific training. Among track-by-detection approaches, LRFS-based trackers have recently gained traction for MV-MOT~\cite{Linh2024,Ong2022}. Rather than learning trajectory behavior from training data, the LRFS framework recursively estimates the multi-object state/trajectory from MV observations while explicitly accounting for uncertainty in the number of objects, false positives/negatives, and data association across camera views, see Fig.~\ref{fig:system_model} for the workflow schematic. As a result, it naturally handles an unknown and time-varying number of objects, heterogeneous observations, and dynamic camera configurations, while generalizing across environments without retraining. This flexibility offers a significant advantage, because 2D training data is widely available and 2D detectors are computationally inexpensive~\cite{yolo26}, whereas acquiring training data for 3D models is difficult and error-prone. 

Existing LRFS-based MV-MOT filters are built upon the multi-sensor generalized labeled multi-Bernoulli (MS-GLMB) filter~\cite{Vo2019}, where the components of the GLMB filtering density can be regarded as weighted MV data association assignments. Since enumerating all assignments is intractable, the filter must be approximated by a tractable subset of significant ones. Generating this subset is the key computational challenge and can be formulated as an NP-hard MDAP. The MS-GLMB filter addresses this problem using a Gibbs sampler~\cite{Vo2019}. However, this sampler suffers from two important limitations. First, under severe occlusions, poor detections, or high object density, it can concentrate on a small number of dominant modes, yielding an assignment set with insufficient diversity to adequately represent association uncertainty. Second, the Gibbs sampler generates assignments as a Markov chain, making each iteration dependent on the previous one and precluding parallel assignment generation. Consequently, existing techniques for parallelizing Gibbs sampling such as chromatic Gibbs sampling do not carry over to MV-MOT.

This article introduces PMV-GLMB, a parallelizable GLMB-based sampler for MV-MOT. PMV-GLMB enables parallel sampling of significant and diverse assignment solutions for approximating the GLMB filtering density that improves the representation of uncertainty for MV fusion. The key observation underlying the approach is that camera views are coupled only through object existence. Conditioned on a sampled existence set, the original MDAP decomposes into independent per-camera linear assignment problems (LAPs), allowing assignments to be generated in parallel across both cameras and sampled existence states. PMV-GLMB combines this decomposition with a dual exploitation-exploration strategy: exploitation generates high-weight solutions through deterministic assignment, while exploration promotes diversity through a controllable random sampler. 

The main contributions of this paper are as follows:
\begin{itemize}
    \item A decomposition of the MV data association problem for GLMB filtering, exploiting the conditional decoupling of camera views through object existence to reduce the NP-hard problem to existence-state sampling followed by independent per-camera LAPs.

    \item A significance-and-diversity assignment sampler, which combines deterministic exploitation for high-weight solutions with stochastic exploration for diversity, addressing both the limited diversity and sequential nature of Gibbs-based truncation.

    \item PMV-GLMB, a parallelizable GLMB-based MV-MOT tracker that supports dynamic camera re-configuration without retraining, applicable to both 2D and 3D~detectors.

    \item Extensive experiments on public MV-MOT benchmarks. PMV-GLMB improves tracking accuracy and runtime over existing LRFS-based baselines, and achieves competitive or superior performance relative to recent deep-learning-based methods. A quantitative analysis further shows that our proposed PMV returns substantially more significant and diverse assignment solutions than Gibbs sampling.
\end{itemize}

The remainder of this paper is organized as follows. Section~\ref{sec:bg} reviews related work on MV-MOT and provides background on the LRFS framework, and the GLMB recursion. Section~\ref{sec:proposed} presents the proposed PMV approach in detail. Section~\ref{sec:exp} reports experimental results and comparisons with state-of-the-art baselines. Section~\ref{sec:concl} concludes the paper.

\section{Background} \label{sec:bg}

This section first introduces related works in the field of MV-MOT. It then provides preliminaries on the LRFS-based Bayesian MV-MOT filter.  
\begin{figure*}
    \centering
    \includegraphics[width=\linewidth]{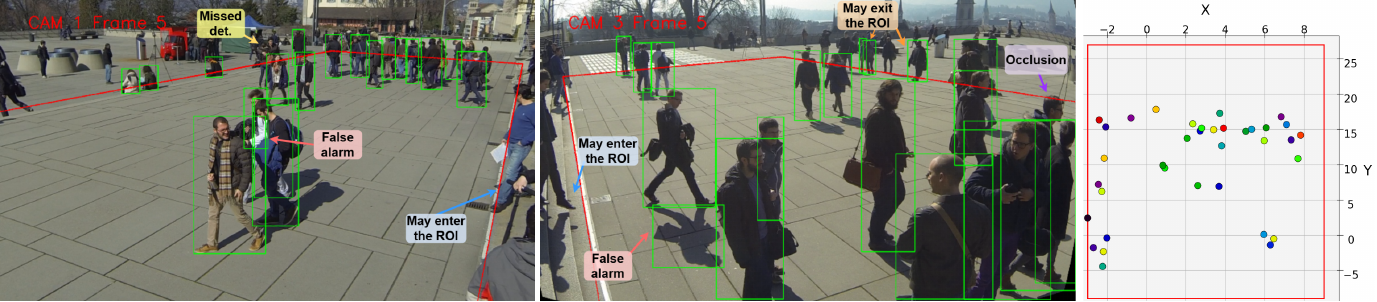}
    \caption{Challenges of MV-MOT under high object density, illustrated using two camera views at the same frame. The red line border marks the region of interest (ROI). This example highlights key tracking difficulties: misdetections and false alarms arising from detector limitations and occlusions, the unpredictable entry and exit of objects within the ROI, and highly uncertain data association across multiple views. The rightmost subfigure displays the corresponding ground truth on the 2D ground-plane.}
    \label{fig:demo}
\end{figure*}

\subsection{Related works}

In the track-by-detection paradigm, the quality of the detector strongly influences downstream tracking performance. Learning-based MV-MOT methods can be broadly divided into feature-level fusion and object-level fusion approaches. Feature-level fusion methods aggregate MV image features in a common ground-plane or bird's-eye-view (BEV) representation for detection and tracking~\cite{Teepe2024a, Teepe2024b, Hou2021, Qiu2022, li2026mciva}. While these methods achieve strong performance, they typically rely on labeled 3D training data and fixed camera configurations. Hence, adapting them to new camera layouts, changing fields of view, or online camera activation and deactivation generally requires further training or calibration-specific tuning, although improved generalization has been reported for certain architectures~\cite{Vora2023}. Moreover, many BEV-based methods output ground-plane trajectories rather than full 3D bounding-box trajectories. In contrast, object-level fusion approaches either estimate and track 3D objects directly using end-to-end query-based architectures~\cite{pang2023standing}, typically built on modern 3D detectors~\cite{wang2022detr3d,liu2022petr}, or associate projected 2D detections and tracklets across views using optimization and graph-based formulations~\cite{Cheng2023, nguyen2022lmgp}. Nonetheless, the generalizability of learning-based methods to different scenarios and adaptability to online changes in camera configurations remain largely uninvestigated.

Bayesian MV-MOT methods provide a model-based alternative without any training. Classical approaches include multiple hypothesis tracking (MHT)~\cite{Wu2009} and joint probabilistic data association (JPDA)~\cite{Cheng2006,Chen2016}. However, MHT relies on deferred-logic (multi-scan) inference, whose hypothesis space grows exponentially with the temporal window and the number of objects, making real-time deployment challenging, while JPDA-based trackers assume a known number of objects and resolve the across-view correspondence in a separate step. In contrast, the LRFS approach performs Bayesian multi-object estimation within a single multi-object density, naturally accommodating an unknown and time-varying number of objects while explicitly representing object existence and data association uncertainty~\cite{Linh2024,Ong2022,Dat2024}. In MV-MOT, this allows 2D detections from multiple cameras to be fused without requiring 3D training data. LRFS-based trackers can also estimate 3D bounding-box trajectories and remain operational under camera activation or deactivation. Such 3D-training-free algorithms are highly attractive in practice because 2D training data is abundant and general-purpose 2D detectors, such as the YOLO family~\cite{yolo26}, offer comparatively lightweight training and robust performance compared with native 3D models.

Recent LRFS-based MV-MOT research has focused primarily on challenges, such as occlusion, and objects entering and exiting the scene at unknown times, as illustrated in Fig.~\ref{fig:demo}. Occlusion handling was addressed through visibility-aware detection models~\cite{Ong2022}, while ID switches were improved in~\cite{Linh2024} by utilizing re-ID features~\cite{Zhang2021,Liang2022,dong2024multi} and an adaptive object birth model. While these advances improve tracking performance under challenging conditions, they do not address the computational bottleneck of MV fusion.

The principal challenge in LRFS-based MV-MOT remains in the fusion of MV observations under cross-view association uncertainty. False positives, misdetections, occlusions, and object entries and exits increase association uncertainty, which LRFS filters represent through collections of weighted association components. Generating a tractable subset of these components to approximate the multi-object filtering density (in the $L_{1}$-norm sense) amounts to solving an NP-hard MDAP~\cite{Vo2019}. Classical MDAP solvers either provide strong optimality guarantees at significant computational cost~\cite{Pattipati1992,Poore1994,Larsen2012}, or trade this guarantee for tractability through heuristics, e.g., GRASP~\cite{Robertson2001} or approximation with bounded suboptimality~\cite{Kuroki2009}. Alternatively, a learning-based solver~\cite{Ayub2023} decomposes the MDAP into a set of LAPs via a reference sensor and combines their solutions with a greedy algorithm. However, this approach produces a single deterministic assignment and relies on labeled training data and known sensor configurations, limiting its generalizability much like other learning-based methods~\cite{Emami2020}. For multi-sensor data fusion, a popular technique proposed in~\cite{Vo2019} utilizes a Gibbs sampler, which draws data association assignments from a tractable distribution that mimics the distribution of the assignment weights.

\subsection{Bayesian LRFS filter for MV-MOT}

This subsection introduces the multi-object state representation, the 3D multi-object dynamic and MV detection models used in MV-MOT, and the GLMB recursion, whose truncation motivates the need for efficient component sampling. Commonly used notation is summarized in Table~\ref{tab:notation}.

\subsubsection{Multi-object state and trajectory}

At frame $k$, an object is represented by a labeled state $\mathbf{x}_{k}=(x_{k},\ell_{k})\in\mathbb{X}\times\mathbb{L}_{k}$, where $x_{k}\in\mathbb{X}$ is the attribute state, and $\ell_{k}\in\mathbb{L}_{k}$ is a unique label used to maintain object identity over time. An object entering at frame $t$ has label $(t,\varphi) \in \mathbb{B}_{t}$, where $\varphi$ is a discrete index to distinguish between objects entering at frame $t$. The label space $\mathbb{L}_{k}$ is the disjoint union $\uplus_{t=0}^{k}\mathbb{B}_{t}$. Following the 3D MV-MOT formulation of~\cite{Ong2022}, the attribute state is
\begin{equation}
    x_{k}=[p_{x}, \dot{p}_{x}, p_{y}, \dot{p}_{y}, p_{z}, \dot{p}_{z}, \iota_{w}, \iota_{l}, \iota_{h}]^{\top},
\end{equation}
where $p_{x}, \dot{p}_{x}, p_{y}, \dot{p}_{y}, p_{z}, \dot{p}_{z}$ denote the kinematic states comprising 3D position and velocity, and $\iota_{w},\iota_{l},\iota_{h}$ are the logarithms of the half-width, half-length, and half-height of the enclosing 3D ellipsoid. 

The multi-object state $\mathbf{X}_{k}\in\mathcal{F}(\mathbb{X}\times\mathbb{L}_{k}$) at frame $k$ is a finite set of labeled states with distinct labels. An object's label remains unchanged throughout its lifetime, and its trajectory is the sequence of labeled states carrying that label. This multi-object representation enables the multi-object trajectory, the set of trajectories of individual objects, to be represented by a time sequence of multi-object states. For notational simplicity, the current frame index $(\cdot)_{k}$ is omitted hereafter, whereas the index for the previous frame, $(\cdot)_{k-1}$, is denoted by $(\cdot)_-$.

\subsubsection{Multi-object dynamic model} \label{ss:mo-dynamic}

At frame $k-1$, given the multi-object state $\mathbf{X}_-$, each constituent object evolves independently. Specifically, each $(x_-,\ell_-) \in \mathbf{X}_-$ either exits with probability $1-P_{S}(x_-,\ell_-)$, or survives with probability $P_{S}(x_-,\ell_-)$ and evolves to a new state $(x,\ell)$, at frame $k$, according to the transition density $f_{S}(x|x_-,\ell_-)\delta_{\ell_-}[\ell]$. New objects enter according to an LMB birth model~\cite{Vo2013} parameterized by the birth probabilities $P_{B}(\ell)$, and birth attribute densities $f_{B}(\cdot,\ell)$, for $\ell\in\mathbb{B}$. The resulting multi-object state $\mathbf{X}$ at frame $k$ comprises the surviving and independently entering objects. The multi-object Markov transition density can be found in~\cite{Vo2013}.

For MV-MOT, we follow~\cite{Ong2022} and model the kinematics using a constant-velocity model, while the parameters of the bounding ellipsoid evolve according to a random walk, i.e., 
\begin{equation}
    f_{S}(x|x_-,\ell_-)=\mathcal{N}\big(x;\mathbf{F}x_-+b,\mathbf{Q}\big),
\end{equation}
where:
\allowdisplaybreaks
\begin{align*}
    \mathbf{F} &= \begin{bmatrix}
                    \boldsymbol{I}_3 (\mathcal{T}) & \boldsymbol{0}_{6 \times 3} \\
                    \boldsymbol{0}_{3 \times 6} & \boldsymbol{I}_3 \\
                 \end{bmatrix}; \quad
    \boldsymbol{I}_3(\mathcal{T}) = \boldsymbol{I}_3 \otimes 
    \begin{bmatrix}
        1 & \mathcal{T} \\
        0 & 1 \\
    \end{bmatrix}; \\
    b &= \begin{bmatrix}\boldsymbol{0}_{1 \times 6} & -\upsilon^{(\iota)}/2\end{bmatrix}^\top; \\
    \mathbf{Q} &= \begin{bmatrix}
                    \operatorname{diag}(\upsilon^{(\zeta)}) \otimes 
                    \begin{bmatrix} \frac{\mathcal{T}^4}{4} & \frac{\mathcal{T}^3}{2} \\ \frac{\mathcal{T}^3}{2} & \mathcal{T}^2 \end{bmatrix}
                    & \boldsymbol{0}_{6 \times 3} \\
                    \boldsymbol{0}_{3 \times 6} & \operatorname{diag}(\upsilon^{(\iota)}) \\
                 \end{bmatrix},
\end{align*}
where $\mathcal{T}$ denotes the sampling period. The 3D vectors $\upsilon^{(\zeta)}$ and $\upsilon^{(\iota)}$ represent the process noise variances corresponding to the kinematic and ellipsoid parameters, respectively.

\subsubsection{Multi-view multi-object observation model}\label{ss:obs-model}

\begin{table}
\centering
\caption{Commonly used notations.}
\label{tab:notation}
\setlength{\tabcolsep}{2.5pt}
\renewcommand{\arraystretch}{1.1}
\begin{tabular}{p{.16\linewidth}p{.79\linewidth}} 
\toprule
\textbf{Notation} & \textbf{Description} \\ 
\hline
$(\cdot)^\top$ & Transpose operator \\ 
$\uplus$ & Disjoint union operator \\
$\otimes$ & Kronecker product \\
$\operatorname{diag}(\cdot)$ & Diagonal operator \\
$\boldsymbol{I}_n$ & $n$-dimensional identity matrix \\
$\boldsymbol{0}_{m \times n}$ & $m$ by $n$ zero matrix \\
$(\cdot)_-$ & Previous frame, $(\cdot)_{k - 1}$ \\ 
$\left\langle f, g \right\rangle$ & $\int f(x) g(x) dx$ \\ 
$\{m:n\}$ & Index set, $\{m, m+1, \ldots, n\}$ \\
$\delta_{A}[B]$  & Kronecker delta, $1$ if $A=B$, else 0 \\
$f^\mathbf{X}$ & Multi-object exponential, $\prod_{\mathbf{x}\in\mathbf{X}}f(\mathbf{x})$,
with $f^{\emptyset}=1$ \\ 
$\mathcal{L}(\mathbf{X})$ & Labels of $\mathbf{X}$, \{$\mathcal{L}(\mathbf{x}):\mathbf{x}\in\mathbf{X}$\} \\ 
$\mathcal{L}(\gamma)$ & Live label set, $\mathcal{L}(\gamma) = \{\ell \in \mathbb{L}: \gamma(\ell) \neq -1_V \}$\\
$|\mathbf{X}|$ & Cardinality of set $\mathbf{X}$ \\ 
$\Delta (\mathbf{X})$ & Distinct label indicator, $\delta_{|\mathbf{X}|} [|\mathcal{L} (\mathbf{X})|]$ \\ 
$\boldsymbol{1}_\mathbf{Y} [\cdot]$ & Inclusion indicator, $1$ if $\mathbf{X} \subseteq \mathbf{Y}$ or $x \in \mathbf{Y}$, else 0 \\
$-1_V$ & Non-existent assignment, $V$-tuple of $-1$'s \\
$\mathcal{F}(\mathbb{X})$ & Class of finite subsets of $\mathbb{X}$ \\
$\mathcal{N}(\cdot; \mu, \Sigma)$ & Gaussian density with mean $\mu$ and covariance $\Sigma$ \\
\bottomrule
\end{tabular}
\end{table}

Following~\cite{Ong2022}, each $\mathbf{x} \in \mathbf{X}$
is either detected by camera $s\!\in\!\{1\!:\!V\}$ with probability $P_{D}^{(s)}(\mathbf{x})$, or not detected with probability $1 - P_{D}^{(s)}(\mathbf{x})$. When detected by camera $s$, it generates a measurement $z=[z_c,z_w,z_h]^\top$, representing a 2D bounding box with center $z_c$, width $z_w$, and height $z_h$, in logarithmic scale, with likelihood
\begin{equation}
    \label{eq:ss-llh}
    g^{(s)}(z|\mathbf{x})=\mathcal{N}\Big(z; h^{(s)}(\mathbf{x}),\operatorname{diag}\big(v^{(s)}\big)\Big),
\end{equation}
where $h^{(s)}(\mathbf{x})$ is the measurement function computed from the camera projection matrix~\cite{Zhang2000}, and $v^{(s)}$ is the vector of noise variances for $z$. In addition to object-generated measurements, camera $s$ also generates clutter, modeled as a Poisson RFS with intensity $\kappa^{(s)}$. 

Let $Z=(Z^{(1)}, \ldots, Z^{(V)})$, where $Z^{(s)}=\{z_{1}, \ldots, z_{M^{(s)}}\}$ denotes the measurement set of camera $s$, and $j=(j^{(1)}, \ldots, j^{(V)})$, where $j^{(s)} \in \{0:M^{(s)}\}$ and $M^{(s)} = |Z^{(s)}|$. Suppose that the labeled state $\mathbf{x}$ is associated with the $j^{(s)}$-th measurement of camera $s$, where $j^{(s)}=0$ indicates a misdetection. We define the single-camera signal-to-noise ratio (SNR) as
\begin{equation}
    \label{eq:ss_obs}
    \psi_{Z^{(s)}}^{(s,j^{(s)})}(\mathbf{x}) =
        \begin{cases}
            \frac{P_{D}^{(s)}(\mathbf{x})g^{(s)}(z_{j^{(s)}}|\mathbf{x})}{\kappa^{(s)}(z_{j^{(s)}})}, & j^{(s)}=1:M^{(s)} \\
            1-P_{D}^{(s)}(\mathbf{x}), & j^{(s)}=0
        \end{cases},
\end{equation}
and the multi-camera SNR as
\begin{equation}
    \label{eq:obs}
    \psi_{Z}^{(j)}(\mathbf{x}) =\prod_{s=1}^{V}\psi_{Z^{(s)}}^{(s,j^{(s)})}(\mathbf{x}).
\end{equation}
In practice, however, the object-to-measurement correspondence is unknown.

Following~\cite{Vo2019}, uncertainty in measurement origin is expressed in terms of extended data associations. An extended association $\gamma$ maps each $\ell \in \mathbb{L}$ to a $V$-tuple $\gamma(\ell)$ that either takes on: $-1_{V}$, the $V$-tuple of all $-1$'s, indicating that $\ell$ does not exist at the current frame; or $(j^{(1)}, \ldots, j^{(V)})$, where $j^{(s)}=0$ indicates $\ell$ is missed by camera $s$, and $j^{(s)} \in \{1:M^{(s)}\}$ indicates $\ell$ generates measurement $z_{j^{(s)}}$. Further, since a measurement can originate from at most one object, $\gamma$ cannot map two distinct labels to the same positive measurement index in any given camera. This condition is commonly referred to as the positive one-to-one property~\cite{Vo2019}. Let $\Gamma$ denote the set of all extended associations satisfying this property, and define the live label set of $\gamma$ by $\mathcal{L}(\gamma)=\{\ell \in \mathbb{L}:\gamma(\ell) \neq -1_{V}\}$. Then the MV multi-object likelihood function is~\cite{Vo2019}
\begin{equation}
    \label{eq:mv_likelihood}
    g(Z|\mathbf{X})\propto\sum_{\gamma\in\Gamma}\delta_{\mathcal{L}(\gamma)}[\mathcal{L}(\mathbf{X})]\Big[\psi_{Z}^{\gamma(\mathcal{L}(\mathbf{\cdot))}}(\cdot)\Big]^{\mathbf{X}}.
\end{equation}
Note that $\gamma(\mathcal{L}(\mathbf{x}))$ retrieves the measurement indices assigned to $\mathbf{x}$, and $\delta_{\mathcal{L}(\gamma)}[\mathcal{L}(\mathbf{X})]$ restricts the sum to extended associations consistent with the current label set $\mathcal{L}(\mathbf{X})$.

\begin{remark}
    When multi-view images are processed by a 3D detector to generate \textit{fused ground-plane detections} (e.g., a set of 3D bounding boxes or ground-plane points), these detections may be treated as the output of a single effective sensor. The likelihood function Eq.~\eqref{eq:mv_likelihood} reduces to the single-sensor multi-object likelihood. 
\end{remark}

\subsubsection{Multi-view GLMB filter} \label{sec:glmb_rec}

Let $\xi_- = \gamma_{1:k-1}$ denote an extended association history up to frame $k-1$, and $\Xi_-$ denote the space of all such extended association histories. Suppose that at frame $k-1$ the multi-object state is characterized by a GLMB density (a labeled multi-object density) of the form~\cite{Vo2014} 
\begin{equation}
    \label{eq:density_glmb}
    \boldsymbol{\pi}_-(\mathbf{X})=\Delta(\mathbf{X})\sum_{\xi_-}w^{(\xi_-)}\delta_{\mathcal{L}(\xi_-)}[\mathcal{L}(\mathbf{X})]\big[p_-^{(\xi_-)}\big]^{\mathbf{X}},
\end{equation}
where the sum is taken over all $\xi_-\in\Xi_-$, and $\mathcal{L}(\xi_-)=\mathcal{L}(\gamma_{k-1})$, $p_-^{(\xi_-)}(\cdot,\ell)$ is the attribute density of object $\ell$ under the association history $\xi_-$, each weight $w^{(\xi_-)}$ is non-negative and satisfies $\sum_{\xi_-}w^{(\xi_-)}=1$. 

Under the multi-object dynamic model of Subsection~\ref{ss:mo-dynamic} and the MV likelihood Eq.~\eqref{eq:mv_likelihood}, the filtering density at frame $k$ is also a GLMB. Following~\cite[Eqs.~(79)–(82)]{vo2024}\footnote{For subsequent developments, it is convenient to express the recursion directly in terms of the extended association $\gamma$ rather than the association $\theta$, and some algebraic manipulation of the standard recursion.}, the GLMB filtering density can be written as
\begin{equation}
    \label{eq:update_glmb}
    \boldsymbol{\pi}(\mathbf{X}) \propto \Delta(\mathbf{X}) \sum_{\xi_-,\gamma}  w^{(\xi_-)}\omega_{Z}^{(\xi_-,\gamma)}\delta_{\mathcal{L}(\gamma)}[\mathcal{L}(\mathbf{X})]\big[p_{Z}^{(\xi_-,\gamma)}\big]^{\!\mathbf{X}},
\end{equation}
where the sum is taken over all $\xi_-\in\Xi_-$, $\gamma\in\Gamma$, and 
\begin{adjustwidth}{-0.85cm}{0cm}
\begin{subequations}
    \small
    \begin{align}
        \label{eq:update_glmb_detail}
        \omega_{Z}^{(\xi_-, \gamma)} & = \big[ \boldsymbol{1}_{\mathcal{L}(\xi_-) \uplus \mathbb{B}} \big]^{\mathcal{L}(\gamma)} \prod_{\ell \in \mathcal{L}(\xi_-) \uplus \mathbb{B}} \eta_{Z}^{(\xi_-,\ell)}(\gamma(\ell)); \\
        p_{Z}^{(\xi_-,\gamma)}(x,\ell) & \propto
        \begin{cases}
            \bigl\langle\Lambda_{S}^{(\gamma(\ell))}(x|\cdot,\ell),p_-^{(\xi_-)}(\cdot,\ell)\bigr\rangle, & \ell\in\mathbb{L}_-\\
            \Lambda_{B}^{(\gamma(\ell))}(x,\ell), &\ell\in\mathbb{B}
        \end{cases}; \\
        \label{eq:eta_def}
        \eta_{Z}^{(\xi_-,\ell)}(j) &=
        \begin{cases}
            1-\bigl\langle P_{S}(\cdot,\ell),p_-^{(\xi_-)}(\cdot,\ell)\bigr\rangle, & \!\!\! \ell \in \mathbb{L}_-,j=-1_{V}\\
            \int \bigl\langle\Lambda_{S}^{\!(j)}(x|\cdot,\ell),p_-^{(\xi_-)}(\cdot,\ell)\bigr\rangle dx, & \!\!\! \ell \in \mathbb{L}_-,j\neq-1_{V}\\
            1-P_{B}(\ell), & \!\!\! \ell\in\mathbb{B},j=-1_{V}\\
            \int\Lambda_{B}^{(j)}(x,\ell)dx, & \!\!\! \ell\in\mathbb{B},j \neq -1_{V}
        \end{cases}; \\
        \Lambda_{S}^{(j)}(x|\varsigma,\ell) &=\psi_{Z}^{(j)}(x,\ell)f_{S}(x|\varsigma,\ell)P_{S}(\varsigma,\ell); \\
        \Lambda_{B}^{(j)}(x,\ell) & =\psi_{Z}^{(j)}(x,\ell)f_{B}(x,\ell)P_{B}(\ell).
    \end{align}
\end{subequations}
\end{adjustwidth}

The number of components in the GLMB filtering density via Eq.~\eqref{eq:update_glmb} grows super-exponentially with time, and practical implementation requires truncating the sum without exhaustive enumeration. Since retaining components with the largest weights minimizes the resulting $L_{1}$ approximation error~\cite{Vo2014}, the key computational challenge is to efficiently sample components with large weights $w^{(\xi_-)}\omega_{Z}^{(\xi_-,\gamma)}$. 

\section{Proposed PMV Approach} \label{sec:proposed}

This section presents the parallelizable multi-view (PMV) approach to efficiently sample significant and diverse components for the MV-GLMB filter. We start with the formulation of this problem in Subsection~\ref{sec:problem}. Subsection~\ref{sec:gibbs} reviews the per-camera factorized weight from which existing Gibbs-based solutions sample. Subsection~\ref{subsec:decoupling-factor} factorizes that weight into a joint existence probability and a conditional assignment weight, which decouples object existence from measurement assignment. The PMV sampler exploits this decoupling in two steps, i.e., Step~1 (Subsection~\ref{subsec:step1}) draws the object existence sets in parallel across the objects, and Step~2 (Subsection~\ref{sec:dual_sampling}) generates the MV assignments for each drawn set in parallel across the cameras and the children~components.

\subsection{Problem statement} \label{sec:problem}

Note from the GLMB recursion in Eq.~\eqref{eq:update_glmb} that each prior or parent component $\xi_-$ generates a (large) collection of children components $(\xi_-,\gamma)$ with weights $w^{(\xi_-)} \omega_{Z}^{(\xi_-,\gamma)}$. Due to the term $[\boldsymbol{1}_{\mathcal{L}(\xi_-) \uplus \mathbb{B}} ]^{\mathcal{L}(\gamma)}$ in the weight increment $\omega_{Z}^{(\xi_-,\gamma)}$, see Eq.~\eqref{eq:update_glmb_detail}, we only need to consider $\gamma\in\Gamma$ with $\mathcal{L}(\gamma) \subseteq \mathcal{L}(\xi_-)\uplus\mathbb{B}$. 

Denoting $\Upsilon^{(1:V)}=\{0:M^{(1)}\} \times \ldots \times\{0:M^{(V)}\}$, and enumerating $\mathcal{L}(\xi_-) \uplus \mathbb{B} = \{\ell_{1:P}\}$, we can represent any extended association $\gamma$ as a $P\times V$ array
\begin{equation}
    \label{eq:output}
    \gamma = \begin{bmatrix}
    \gamma (\ell_1) \\
    \gamma (\ell_2) \\
    \vdots \\
    \gamma (\ell_P)
    \end{bmatrix} = \begin{bmatrix}
    \gamma^{(1)} (\ell_1) & \gamma^{(2)} (\ell_1) & \cdots & \gamma^{(V)} (\ell_1) \\
    \gamma^{(1)} (\ell_2) & \gamma^{(2)} (\ell_2) & \cdots & \gamma^{(V)} (\ell_2) \\
    \vdots & \vdots & \ddots & \vdots \\
    \gamma^{(1)} (\ell_P)& \gamma^{(2)} (\ell_P)& \cdots & \gamma^{(V)} (\ell_P)
    \end{bmatrix},
\end{equation}
where each row $\gamma(\ell_n)$ takes a value in $-1_V \uplus \Upsilon^{(1:V)}$. Since the rows of Eq.~\eqref{eq:output} are indexed exclusively by labels in $\mathcal{L}(\xi_-) \uplus \mathbb{B}$, the condition $\mathcal{L}(\gamma) \subseteq \mathcal{L}(\xi_-) \uplus \mathbb{B}$ is automatically enforced, and the indicator $[\boldsymbol{1}_{\mathcal{L}(\xi_-) \uplus \mathbb{B}}]^{\mathcal{L}(\gamma)}$ in Eq.~\eqref{eq:update_glmb_detail} can be omitted. The weight increment Eq.~\eqref{eq:update_glmb_detail}, therefore, can be rewritten as
\begin{equation}
    \label{eq:new_w}
    \omega_{Z}^{\left(\xi_-,\gamma\right)}=\boldsymbol{1}_{\Gamma}[\gamma]\prod_{n=1}^{P}\eta_{Z}^{(\xi_-,\ell_{n})}(\gamma(\ell_{n})).
\end{equation}
The weight increment in Eq.~\eqref{eq:new_w} comprises local label-wise contributions coupled only through the global feasibility constraint $\boldsymbol{1}_{\Gamma}[\gamma]$ which assigns zero weight to any $\gamma$ that violates the positive one-to-one property. We denote by $\Gamma_{\xi_-}$ the set of feasible arrays of a parent $\xi_-$.

Since the prior weight $w^{(\xi_-)}$ is fixed for a given parent, sampling GLMB components $(\xi_-, \gamma)$ with large weights $w^{(\xi_-)} \omega_{Z}^{(\xi_-,\gamma)}$ reduces to generating significant $P\times V$ arrays in $\Gamma_{\xi_-}$. Here, \textit{significant} means having large weight increments as per Eq.~\eqref{eq:new_w}, whereas \textit{diverse} means covering multiple plausible regions of the association space for adequate representation of uncertainty in the GLMB filtering density. In addition, we require the generation procedure to be \textit{parallelizable} across both camera views and children components, so that the runtime does not grow with the number of cameras. 

\subsection{Gibbs sampling} \label{sec:gibbs}

This subsection reviews the Gibbs-based truncation of~\cite{Vo2019} and the approximate weight factorized across the cameras, from which existing solutions sample. GLMB components $(\xi_-, \gamma)$ with high weights in Eq.~\eqref{eq:new_w} can be generated by sampling from a distribution that mimics the component weights. The most direct choice is
\begin{equation}
    \label{eq:pi_exact}
    \pi(\gamma)\propto\boldsymbol{1}_{\Gamma}[\gamma]\prod_{n=1}^{P}\eta_{Z}^{(\xi_-,\ell_{n})}(\gamma(\ell_{n})).
\end{equation}
This sampling process can be performed using a standard Gibbs sampler, where the row $\gamma(\ell_n)$ of Eq.~\eqref{eq:output} is sampled conditionally on the rows of the remaining labels. However, computing the conditionals requires evaluating $\eta_Z^{(\xi_-, \ell_n)}$ for each label over the joint space $\Upsilon^{(1:V)}$, whose size $\prod_{s=1}^V (M^{(s)} + 1)$ grows exponentially with the number of cameras. Consequently, the computational and memory overhead is impractical for real-time MV-MOT. Alternatively, one can employ a more computationally efficient proposal distribution.

In the GLMB weight of Eq.~\eqref{eq:eta_def}, the contribution of each live label $\ell \in \mathcal{L}(\gamma)$ can be written as
\begin{equation}
    \label{eq:eta_label_contribution}
    \eta_{Z}^{(\xi_{-},\ell)}(\gamma(\ell))=r^{(\xi_{-})}(\ell) \bar{\Psi}_{Z}^{(\xi_{-},\ell)}(\gamma(\ell)),
\end{equation}
where
\begin{subequations}
    \begin{align}
        \label{eq:r_pred}
        r^{(\xi_{-})}(\ell) & \!=\!\boldsymbol{1}_{\mathbb{B}}[\ell] P_{B}(\ell)+\boldsymbol{1}_{\mathbb{L}_{-}} [\ell]\bar{P}_{S}^{(\xi_{-})}(\ell);\\
        \label{eq:pbar_S}
        \bar{P}_{S}^{(\xi_{-})}(\ell) & \!=\!\bigl\langle P_{S}(\cdot,\ell),p_{-}^{(\xi_{-})}(\cdot,\ell)\bigr\rangle,
    \end{align}
\end{subequations}
and $\bar{\Psi}_{Z}^{(\xi_{-},\ell)}(j)=\langle\psi_{Z}^{(j)}(\cdot,\ell),\bar{p}^{(\xi_{-})}(\cdot,\ell)\rangle$ is the \textit{joint camera likelihood factor}. In Eq.~\eqref{eq:eta_label_contribution}, the predicted existence probability $r^{(\xi_{-})}(\ell)$ depends on the label alone, whereas $\bar{\Psi}_{Z}^{(\xi_{-},\ell)}$ depends on the association $\gamma(\ell)$, a decomposition exploited in Subsection~\ref{subsec:decoupling-factor}.

Following~\cite{Vo2019}, we exploit the product form of the multi-camera SNR in Eq.~\eqref{eq:obs} and approximate the joint camera likelihood factor $\bar{\Psi}_{Z}^{(\xi_{-},\ell)}$ by the product of the per-camera factors of Eq.~\eqref{eq:vartheta}, keeping $r^{(\xi_{-})}(\ell)$ unchanged. This approximation is exact when $V=1$ and yields the approximate GLMB weight, i.e.,
\begin{equation}
    \label{eq:new_w_factor}
    \tilde{\omega}_{Z}^{(\xi_-,\gamma)} \triangleq  [1-r^{(\xi_{-})}(\cdot)]^{\mathcal{L}(\xi_{-})\uplus\mathbb{B}} \; \hat{\pi}^{(\xi_-)}(\gamma),
\end{equation} 
where 
\begin{adjustwidth}{-0.9cm}{0cm}
\begin{subequations}
    \small
    \begin{align}
        \label{eq:pi_hat}
        \hat{\pi}^{(\xi_-)}(\gamma) & \!=\!\boldsymbol{1}_{\Gamma}[\gamma]\left[\frac{r^{(\xi_{-})}(\cdot)}{1-r^{(\xi_{-})}(\cdot)}\prod_{s=1}^{V}\vartheta_{s}^{(\xi_{-},\cdot)}(\gamma^{(s)}(\cdot))\right]^{\mathcal{L}(\gamma)};\\ 
        \label{eq:vartheta}
        \vartheta_{s}^{(\xi_{-},\ell)}(j^{(s)}) & \!=\!\bigl\langle\psi_{Z^{(s)}}^{(s,j^{(s)})}(\cdot,\ell),\bar{p}^{(\xi_{-})}(\cdot,\ell)\bigr\rangle;\\
        \label{eq:single_pred_density}
        \bar{p}^{(\xi_{-})}(x,\ell) & \!=\!\boldsymbol{1}_{\mathbb{B}}[\ell] f_{B}(x,\ell)\!+\!\boldsymbol{1}_{\mathbb{L}_{-}}[\ell]\frac{\langle f_{S}(x|\cdot,\ell)P_{S}(\cdot,\ell),p_{-}^{(\xi_{-})}(\cdot,\ell)\rangle}{\bar{P}_{S}^{(\xi_{-})}(\ell)}.
    \end{align}
\end{subequations}
\end{adjustwidth} 
Conditioned on the association history $\xi_-$, the approximate weight defines the proposal
\begin{equation}
    \label{eq:eta_factor}
    \hat{\pi}(\gamma)=\hat{\pi}^{(\xi_-)}(\gamma)\propto\tilde{\omega}_{Z}^{(\xi_-,\gamma)}.
\end{equation} 
Sampling from Eq.~\eqref{eq:eta_factor} is efficient since the number of per-label evaluations for computing the conditionals reduces from $\prod_{s=1}^V (M^{(s)}+1)$ to $\sum_{s=1}^V (M^{(s)}+1)$, scaling linearly rather than exponentially with $V$. Current LRFS-based MV-MOT solutions~\cite{Linh2024, Ong2022} accordingly employ Gibbs sampling to draw $\gamma$ from $\hat{\pi}$.
However, parallelization remains limited due to the inherently sequential nature of the Gibbs sampler.
\begin{figure*}
    \centering
    \includegraphics[width=\linewidth]{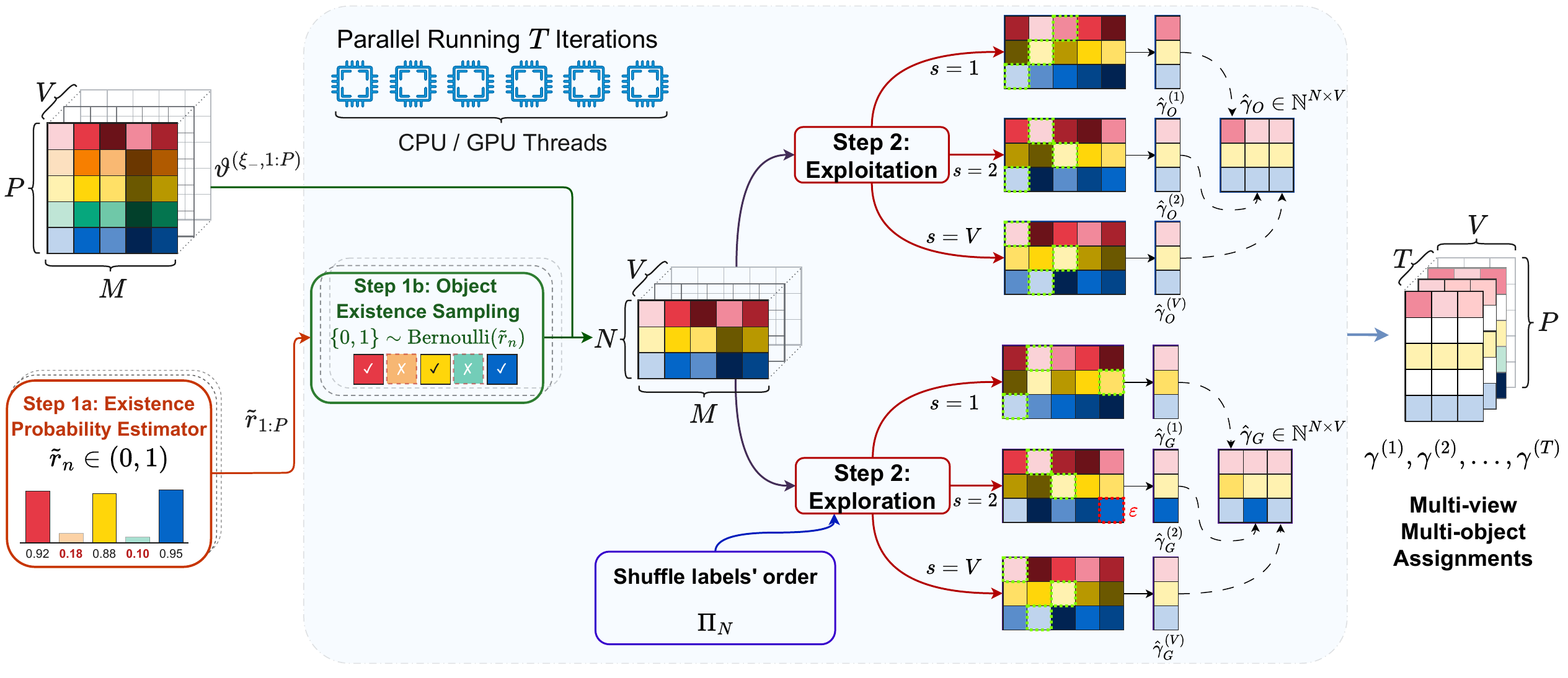}
    \caption{Illustration of our proposed PMV sampler: brighter colors indicate more likely associated measurements, while white signifies exited objects.}
    \label{fig:proposal}
\end{figure*}

\subsection{Multi-view weight decoupling} \label{subsec:decoupling-factor}

While efficient, generating associations from the proposal via the Gibbs sampler is not highly parallelizable. In this proposal, the only coupling among the columns $\gamma^{(1)},\ldots,\gamma^{(V)}$ of the array Eq.~\eqref{eq:output} is the element $-1_V$ of Eq.~\eqref{eq:pi_hat}, which fills the entire row of a label that does not exist. \textit{Consequently, once the existence status of all labels is known, this coupling is resolved and the association solutions can be determined independently, and hence in parallel, on each camera.} The analysis below illustrates how the component weight can be conditionally decoupled among cameras, with the aim of designing a proposal distribution from which the children components can be sampled in parallel.

The GLMB weight increment $\omega_{Z}^{(\xi_{-},\gamma)}$ in Eq.~\eqref{eq:update_glmb_detail} can be decomposed using conditional probability as
\begin{equation}
    \label{eq:chain_rule}
    \omega_{Z}^{(\xi_{-},\gamma)} =
    \sum_{L \subseteq \mathcal{L}(\xi_-) \uplus \mathbb{B}} \omega^{(\xi_{-})}(L) \,
    \omega_{Z}^{(\xi_{-})}(\gamma|L),
\end{equation}
where $\omega^{(\xi_{-})}(L)$ is the predicted joint existence probability~(JEP) of $L$ conditioned on the parent component $\xi_-$, and is given by
\begin{equation}
    \label{eq:pred-jep}
    \omega^{(\xi_-)}(L) = [r^{(\xi_-)}(\cdot)]^{L}[1-r^{(\xi_-)}(\cdot)]^{(\mathcal{L}(\xi_-) \uplus \mathbb{B})-L},
\end{equation}
and $\omega_{Z}^{(\xi_{-})}(\gamma|L)$ is computed from the joint camera likelihood factor, i.e.,
\begin{equation}
    \label{eq:w_gamma_con_Lgamma}
    \omega_{Z}^{(\xi_{-})}(\gamma|L) = \delta_{\mathcal{L}(\gamma)}[L]\, \boldsymbol{1}_{\Gamma}[\gamma]\left[\bar{\Psi}_{Z}^{(\xi_{-},\cdot)}(\gamma(\cdot))\right]^{L}.
\end{equation}
Here, the indicator function $\delta_{\mathcal{L}(\gamma)}[L]$ ensures invalid terms are not included in the sum Eq.~\eqref{eq:chain_rule}.

Using the proposal of the form in Eq.~\eqref{eq:chain_rule} is advantageous since it decouples the sampling procedure into two steps: first sampling the live label set $L$; and second sampling $\gamma$ conditioned on $L$, which allows for parallel computation as discussed earlier. Thus, it motivates us to construct the proposal of the form:
\begin{equation}
    \label{eq:I_gamma_conditional}
    \tilde{\pi}(\gamma) = \sum_{L \subseteq \mathcal{L}(\xi_-) \uplus \mathbb{B}}  \check{\pi}(L)\,\tilde{\pi}(\gamma | L) .
\end{equation} 
The rationale for using this proposal is that if we use $\omega^{(\xi_{-})}(L)$ in place of $\check{\pi}(L)$ to sample $L$, the samples are generated without considering the current observation $Z$. Consequently, this produces children components with insignificant GLMB weights that will be discarded later on. Ideally, $L$ should be sampled using the JEP computed from the GLMB weight increment Eq.~\eqref{eq:update_glmb_detail}, as it incorporates the data $Z$. However, computing this exact JEP requires summing over all valid data associations, which is computationally intractable. Hence, we must resort to an approximation of the JEP to construct $\check{\pi}(L)$. In this work, we approximate the exact JEP using the product of measurement-updated marginal existence probabilities. This approach is data-driven and allows for parallel sampling across the labels. The details are provided in Subsection~\ref{subsec:step1}.

For the assignment term $\tilde{\pi}(\gamma \vert{} L)$, ideally one would use Eq.~\eqref{eq:w_gamma_con_Lgamma} as the proposal distribution to sample the multi-sensor assignments. However, this approach prevents parallelization across sensors and demands high computational resources. To address this, we approximate the joint camera likelihood factor in Eq.~\eqref{eq:w_gamma_con_Lgamma} using the per-camera product from Eq.~\eqref{eq:new_w_factor}, which yields the conditional weight under $\mathcal{L}(\gamma) = L$, i.e.,
\begin{equation}
    \label{eq:approx_w_gamma_con_Lgamma}
    \tilde{\omega}_{Z}^{(\xi_{-})}(\gamma|L) \propto \prod_{s=1}^{V} \boldsymbol{1}_{\Gamma^{(s)}(L)}[\gamma^{(s)}] \left[\vartheta_{s}^{(\xi_{-},\cdot)}(\gamma^{(s)}(\cdot))\right]^{L},
\end{equation}
where
\begin{equation}
    \small
    \label{eq:feasible_set}
    \begin{aligned}
        \Gamma^{(s)}\big(L\big) \triangleq \Big\{ &\gamma^{(s)} : \mathcal{L}(\xi_-) \uplus\mathbb{B} \to \{-1, 0, 1, \dots, M^{(s)}\} \;\Big|\; \\
        & \gamma^{(s)}(\ell) = -1 \Leftrightarrow \ell \notin L, \\
        \quad &\gamma^{(s)}(\ell) = \gamma^{(s)}(\ell') > 0 \Rightarrow \ell = \ell' \Big\}
    \end{aligned}.
\end{equation}
Compared to Eq.~\eqref{eq:w_gamma_con_Lgamma}, the validity of $\gamma$ reduces to ensuring $\gamma^{(s)} \in \Gamma^{(s)}(L)$ independently for each camera $s$, which also enforces $\mathcal{L}(\gamma) = L$. Since Eq.~\eqref{eq:approx_w_gamma_con_Lgamma} is a product over the cameras, $\tilde{\pi}(\gamma | L)$ can be constructed from it such that the assignments for the live labels are sampled independently for each camera, see Subsection~\ref{sec:dual_sampling} for more details.

Accordingly, the PMV sampler consists of two steps. \textbf{Step~1} draws live label sets $L$ from $\check{\pi}(L)$, and \textbf{Step~2} generates significant and diverse assignment solutions for each drawn $L$ by sampling from $\tilde{\pi}(\gamma | L)$. The full procedure is summarized in Alg.~\ref{alg:pmv} and depicted in Fig.~\ref{fig:proposal}. For clarity, both steps are described for a single parent component $\xi_-$, whose iteration budget $T^{(\xi_-)}$ is written simply as $T$. Let $M \triangleq \max_{s\in {1:V}}(M^{(s)} + 1)$ denote the largest number of elements in $\{0 : M^{(s)}\}$ over $V$ cameras.

\begin{algorithm}[t]
\small
\caption{PMV sampler}
\label{alg:pmv}
\KwIn{$\vartheta^{(\xi_-, 1:P)}, T, \rho, \epsilon$}
\KwOut{$\gamma^{(1)}, \gamma^{(2)}, \ldots, \gamma^{(T)}$}
$T_O \leftarrow \max(1, \lfloor \rho T \rfloor)$ \;
$\tilde{r}_{1:P} \leftarrow \textsc{Existence\_Probability}(\vartheta^{(\xi_-, 1:P)})$ \tcp*{Step 1a}
$\phi_{1:P}^{(t)} \sim \mathrm{Bernoulli}(\tilde{r}_{1:P}), t = 1 \, \KwTo \, T$ \KwSty{in parallel} \tcp*{Step 1b}
\For(\tcp*[f]{Step 2}){$t = 1$ \KwTo $T$ \KwSty{in parallel}}{
    $L^{(t)} \leftarrow \{\ell_n : \phi_n^{(t)} = 1\}$\; 
    $\bar{L}^{(t)} \leftarrow (\mathcal{L}(\xi_-) \uplus\mathbb{B}) - L^{(t)}$ \;
    $\vartheta \leftarrow \{\vartheta^{(\xi_-, \ell_n)}: \ell_n \in L^{(t)}\}$ \;

    $\gamma^{(t)}(\ell) \leftarrow -1_V$ \KwSty{for} $\ell \in \bar{L}^{(t)}$ \;
    
    \uIf{$t \leq T_O$}{
        $\gamma^{(t)}(L^{(t)}) \leftarrow \textsc{Exploitation\_Mode}(\vartheta)$\;
    }
    \Else{
        $\gamma^{(t)}(L^{(t)}) \leftarrow \textsc{Exploration\_Mode}(\vartheta, \epsilon)$\;
    }
}
\Return $\gamma^{(1)}, \ldots, \gamma^{(T)}$
\end{algorithm}

\subsection{Step\! 1:\! Parallelizable object existence sampling}\label{subsec:step1}

This step draws live label sets $L$ from the existence term $\check{\pi}(L)$ of Eq.~\eqref{eq:I_gamma_conditional}. It proceeds in two stages. Step~1a relaxes the constraint that couples the labels in Eq.~\eqref{eq:pi_hat} and computes a per-label existence probability in closed form from the MV measurements. Proposition~\ref{prop:existence} below identifies the distribution those probabilities parameterize, a product of $P$ Bernoulli factors, which Step~1b samples with $P$ independent trials.

\subsubsection{Step 1a: Per-label existence probabilities}

Since computing the exact JEP conditioned on $Z$ is infeasible, we construct our proposal for sampling $L$ using marginal existence probabilities, avoiding the need to sum over all valid data associations. Like the exact weight in Eq.\eqref{eq:new_w}, the approximate weight in Eq.\eqref{eq:new_w_factor} retains the feasibility indicator $\boldsymbol{1}_\Gamma$ via Eq.~\eqref{eq:pi_hat}. By removing this indicator, we relax the association constraint, which makes the marginal computationally tractable and allows us to write
\begin{equation}
    \label{eq:relaxed_w}
    \begin{split}
        \hat{\omega}_{Z}^{(\xi_-,\gamma)} \triangleq
        & \Bigl[r^{(\xi_{-})}(\cdot) \prod_{s=1}^{V} \vartheta_{s}^{(\xi_{-},\cdot)}\bigl(\gamma^{(s)}(\cdot)\bigr)\Bigr]^{\mathcal{L}(\gamma)}\\
        & \times\bigl[1-r^{(\xi_{-})}(\cdot)\bigr]^{(\mathcal{L}(\xi_{-})\uplus\mathbb{B})-\mathcal{L}(\gamma)},
    \end{split}
\end{equation}
which is Eq.~\eqref{eq:new_w_factor} with that indicator removed and the factor $[1-r^{(\xi_{-})}(\cdot)]^{\mathcal{L}(\xi_{-})\uplus\mathbb{B}}$ distributed over the labels, so that $\tilde{\omega}_{Z}^{(\xi_-,\gamma)}=\boldsymbol{1}_\Gamma[\gamma]\, \hat{\omega}_{Z}^{(\xi_-,\gamma)}$ for every array $\gamma$ of the form Eq.~\eqref{eq:output}, where $\hat{\omega}_Z^{(\xi_-, \gamma)}$ denotes the \textit{unconstrained} weight. Let $\tilde{\Gamma}\supseteq\Gamma_{\xi_-}$ denote the set of all such arrays, obtained by dropping the positive one-to-one property. The two weights therefore coincide on $\Gamma_{\xi_-}$, so any statement made in terms of $\tilde{\omega}_{Z}^{(\xi_-,\gamma)}$ over $\Gamma_{\xi_-}$ remains valid for $\hat{\omega}_{Z}^{(\xi_-,\gamma)}$. Eq.~\eqref{eq:relaxed_w} is a product over the labels $\ell_{1:P}$, where each live label contributes $r^{(\xi_{-})}(\ell_n)\prod_{s}\vartheta_{s}^{(\xi_{-},\ell_n)}$, and $1-r^{(\xi_{-})}(\ell_n)$ otherwise.

We therefore need to evaluate the unnormalized JEP of the relaxed weight,
\begin{equation}
    \label{eq:relaxed_jep}
    \hat{\omega}_Z^{(\xi_{-})}(L) \triangleq \sum_{\tilde{\gamma}\in\tilde{\Gamma}} \delta_{\mathcal{L}(\tilde{\gamma})}[L]\, \hat{\omega}_{Z}^{(\xi_{-},\tilde{\gamma})}.
\end{equation}
Since $\tilde{\Gamma}$ imposes no constraint across the rows of $\tilde{\gamma}$, the sum in Eq.~\eqref{eq:relaxed_jep} factorizes over the labels and, within the row of a live label, over the cameras (Appendix~A.2). A label $\ell_n \notin L$ then contributes $1-\bar{r}_n$, where $\bar{r}_n \triangleq r^{(\xi_-)}(\ell_n)$ is the predicted existence probability of Eq.~\eqref{eq:r_pred}. A label $\ell_n \in L$ contributes $\bar{r}_n$ times, for each camera $s$, the sum of its per-camera factors of Eq.~\eqref{eq:vartheta} over the misdetection index and the $M^{(s)}$ measurements. This sum marginalizes over all possible associations of the live label on camera $s$, yielding its single-camera measurement-evidence factor. For convenience, we express this factor as $1-D_n^{(s)}$, where
\begin{equation}
    \label{eq:delta_def}
    D_{n}^{(s)} \triangleq 1-\sum_{j^{(s)}=0}^{M^{(s)}} \vartheta_{s}^{(\xi_-,\ell_n)}(j^{(s)}),\qquad s=1,\ldots,V,
\end{equation}
which is evaluated once per object-camera pair and, since Eq.~\eqref{eq:vartheta} involves no other camera, independently in parallel across the $V$ cameras. Eq.~\eqref{eq:delta_def} coincides with the single-camera update factor of the multi-sensor Bernoulli filter~\cite{Vo2012,Ristic2013} when its attribute density is fixed at the predicted density $\bar{p}^{(\xi_-)}$. Remark~\ref{rem:bernoulli} in Appendix~A.3 gives its explicit form and its relation to that filter's existence~recursion.

The proposition below evaluates this quantity in closed form, yielding one existence probability per label from $\bar r_n$ and $D_{n}^{(1:V)}$, and identifies the distribution over existence sets that these $P$ probabilities define.
\begin{proposition}
    \label{prop:existence}
    Let $\hat{\omega}_Z^{(\xi_{-},\tilde{\gamma})}$ be the relaxed weight of Eq.~\eqref{eq:relaxed_w} on $\tilde{\Gamma}$, and
    \begin{equation}
        \label{eq:r_product}
        r_{n,Z}^{(V)} \triangleq
        \frac{\bar{r}_n \prod_{s=1}^{V} \bigl(1 - D_{n}^{(s)}\bigr)}
        {1 - \bar{r}_n + \bar{r}_n \prod_{s=1}^{V} \bigl(1 - D_{n}^{(s)}\bigr)},
        \quad n=1,\ldots,P .
    \end{equation}
    Then $\hat{\omega}_Z^{(\xi_{-},\cdot)}$ has non-zero finite total mass
    \begin{equation}
        \label{eq:norm_const}
        C^{(\xi_{-})} \triangleq \sum_{\tilde{\gamma}\in\tilde{\Gamma}}\!\!
        \hat{\omega}_Z^{(\xi_{-},\tilde{\gamma})}
        =\prod_{n=1}^{P}\Bigl(1-\bar{r}_{n}+\bar{r}_{n}
        \prod_{s=1}^{V}\bigl(1-D_{n}^{(s)}\bigr)\Bigr),
    \end{equation}
    and its normalized JEP, Eq.~\eqref{eq:relaxed_jep}, satisfies for every
    $L\subseteq\mathcal{L}(\xi_{-})\uplus\mathbb{B}$,
    \begin{equation}
        \label{eq:sum_jep_marginal}
        \frac{1}{C^{(\xi_{-})}}\hat{\omega}_Z^{(\xi_{-})}(L)
        =\!\!\prod_{n:\,\ell_{n}\in L}\!\! r_{n,Z}^{(V)}
        \prod_{n:\,\ell_{n}\notin L}\!\!\bigl(1-r_{n,Z}^{(V)}\bigr).
    \end{equation}
\end{proposition}

The proof is given in Appendix~A.2, which also establishes $r_{n,Z}^{(V)}\in[0,1]$. The right-hand side of Eq.~\eqref{eq:sum_jep_marginal} is the label distribution of an LMB random finite set with existence probabilities $r_{1:P,Z}^{(V)}$, which Eq.~\eqref{eq:r_product} supplies in closed form, with no recursion over the cameras and no Markov chain over the labels. In practice, our proposal takes the measurement-updated existence probability of object $\ell_n$ as the clipped value of $r_{n,Z}^{(V)}$, i.e.,
\begin{equation}
    \small
    \label{eq:r_clip}
    r_{Z}^{(\xi_-)}(\ell_n) = \tilde{r}_n\!=\!\begin{cases}
        \min \big(\max(r_{n,Z}^{(V)}, \sigma),\, 1 - \sigma\big), \!\!\!& \ell_n \in \mathbb{L}_- \\
        \min \big(\max(r_{n,Z}^{(V)}, \sigma),\, P_{B}(\ell_n)\big), \!\!\! & \ell_n \in \mathbb{B} 
    \end{cases},
\end{equation}
where $\sigma$ denotes the machine precision. Clipping ensures numerical stability, and the upper bound $P_{B}(\ell_n)$ for new-entry labels prevents the birth probability from being dominated by the MV measurement likelihood.

We adopt as the existence term of Eq.~\eqref{eq:I_gamma_conditional} the JEP computed from the marginal existence probabilities, i.e.,
\begin{equation}
    \label{eq:tildepi_Lgamma}
    \check{\pi}(L) = [r_{Z}^{(\xi_-)}(\cdot)]^{L}
    [1 - r_{Z}^{(\xi_-)}(\cdot)]^{(\mathcal{L}(\xi_-) \uplus \mathbb{B}) - L},
\end{equation}
which differs from the predicted JEP of Eq.~\eqref{eq:pred-jep} only in that the predicted existence probability $r^{(\xi_-)}(\cdot)$ is replaced by its measurement-updated counterpart $r_{Z}^{(\xi_-)}(\cdot)$. Proposition~\ref{prop:existence} therefore holds exact for the unclipped parameters, and Remark~\ref{rem:coverage} records what the clipping changes. Relative to the exact JEP, Eq.~\eqref{eq:tildepi_Lgamma} involves two approximations, i.e., the camera factorization already made in Eq.~\eqref{eq:new_w_factor}, and the relaxation of $\boldsymbol{1}_\Gamma$. Further, in applications with low measurement noise, e.g., camera-based object tracking, the data association is generally unambiguous. Together with strict measurement gating, this concentrates the mass of $\hat{\omega}_Z^{(\xi_{-},\cdot)}$ on the feasible arrays $\Gamma_{\xi_-}$, so that Eq.~\eqref{eq:relaxed_jep} is close to the same sum restricted to $\Gamma_{\xi_-}$. Moreover, the use of marginal existence probabilities is well justified in the probabilistic data association filter literature~\cite{bar1975tracking,fortmann1983sonar}, where objects are assumed to exist independently of one another.

\subsubsection{Step 1b: Drawing the existence set}

Given the marginal existence probabilities $\tilde{r}_{1:P}$ computed in Step~1a, this sampler draws $T$ live label sets $L^{(1)}, \ldots, L^{(T)}$ from $\check{\pi}(L)$ of Eq.~\eqref{eq:tildepi_Lgamma}. Since that distribution treats the labels as independent, the status of each label $\ell_n$ is sampled by an independent Bernoulli trial. Specifically, the status of label $\ell_n$ at the $t$-th iteration is a binary indicator $\phi_n^{(t)} \in \{0, 1\}$, where $\phi_n^{(t)} = 1$ indicates a live label and $\phi_n^{(t)} = 0$ otherwise, i.e.,
\begin{equation}
    \label{eq:alive_indicator}
    \phi_n^{(t)} \sim \mathrm{Bernoulli}(\tilde{r}_n),
    \quad \text{with} \quad
    \mathrm{Pr}(\phi_n^{(t)} = 1) = \tilde{r}_n,
\end{equation}
for $n = 1, \ldots, P$ and $t = 1, \ldots, T$. Given the enumerated label set $\{\ell_{1:P}\}$, a tuple $(\phi_1^{(t)},\ldots,\phi_P^{(t)})$ is the equivalent representation of the live label set $L^{(t)}=\{\ell_n : \phi_n^{(t)}=1\}$ of the $t$-th child component. These $T \times P$ trials require no Markov chain, no burn-in and no ordering of the labels, so \textit{this sampling step is executed in parallel across all objects and iterations}.

\subsection{Step 2: Parallelizable assignment sampling} \label{sec:dual_sampling}

Given a live label set $L$ drawn in Step~1, let $L = \{\ell_{1:N}\}$ with $N = |L| \leq P$ be an enumeration of its labels. This section outlines the method to sample the assignment solutions for these objects. A natural choice of the assignment term $\tilde{\pi}(\gamma | L)$ in Eq.~\eqref{eq:I_gamma_conditional} is $\tilde{\omega}_{Z}^{(\xi_{-})}(\gamma|L)$ defined in Eq.~\eqref{eq:approx_w_gamma_con_Lgamma}. Nevertheless, to achieve both significance and diversity among the sampled assignments, it is advantageous to employ a multimodal proposal distribution. For instance, one mode can be designed to guide samples toward high-likelihood regions, while another serves to enhance sample diversity. It requires the conditional $\tilde{\pi}(\gamma | L)$ to be written as 
\begin{equation}
    \tilde{\pi}(\gamma | L) =
    \sum_{m\in\mathbb{M}} \rho_m \prod_{s=1}^{V} \boldsymbol{1}_{\Gamma^{(s)}(L)}[\gamma^{(s)}] \, \tilde{\pi}^{(s)}_m (\gamma^{(s)}| L),
\end{equation}
where $\mathbb{M}$ is a set of discrete sampling modes with each mode $m$ having a non-negative weight $\rho_m$ satisfying $\sum_{m\in\mathbb{M}} \rho_m=1$. The factorization in each mode enables parallel computation across all $V$ cameras. The indicators assign zero probability to invalid assignments and to those with $\mathcal{L}(\gamma) \neq L$. The following subsection first outlines a procedure for sampling from $\tilde{\pi}(\gamma | L)$. The exact form of this distribution follows naturally from the sampling process and is provided at the~end.

\subsubsection{Assignment generation}
Each live-label-set sample $L$ obtained in Step 1 is processed in the \textit{exploitation} mode with probability $\rho$, or the \textit{exploration} mode with probability $1-\rho$, to generate the full assignment $\gamma$. In both cases, the solution entries corresponding to non-existent labels, i.e., $(\mathcal{L}(\xi_-) \uplus \mathbb{B}) - L$, are set to $-1_V$. Based on the selected mode, the remaining portion of the assignment solution corresponding to live labels is then sampled independently and in parallel across all cameras.

\paragraph{\textbf{Exploitation mode:}}
This mode focuses on selecting significant samples, specifically those corresponding to high GLMB weights in Eq.~\eqref{eq:update_glmb_detail}. Exploiting the observation that the per-camera probabilities provide a reasonable approximation of the joint camera likelihood factor, we select $\gamma^{(s)}$ that maximizes the product of these per-camera probabilities:
\begin{equation}
    \label{eq:optim_sol}
    \hat{\gamma}_{O}^{(s)}=\arg\max_{\gamma^{(s)}\in\Gamma^{(s)}(L)}\prod_{\ell \in L}\vartheta_{s}^{(\xi_{-},\ell)}(\gamma^{(s)}(\ell)).
\end{equation}
For each camera, this is equivalent to sampling from a deterministic distribution centered at the optimal assignment:
\begin{equation}
    \tilde{\pi}^{(s)}_O (\gamma^{(s)}| L)=\delta_{\hat{\gamma}_{O}^{(s)}}[\gamma^{(s)}].
\end{equation}
Eq.~\eqref{eq:optim_sol} can be formulated as a standard LAP that is solved using the Hungarian algorithm~\cite{kuhn1955hungarian} or the more computationally efficient Jonker-Volgenant method~\cite{Jonker1987}. The pseudocode for this mode is provided in Alg.~\ref{alg:exploitation}. Crucially, \textit{these per-camera LAP solvers are executed in parallel across all~cameras}.
\begin{remark} \label{rem:cache}
    In general, solving the optimization problem Eq.~\eqref{eq:optim_sol} incurs cubic complexity. However, $\vartheta$ is fixed within a parent component, so $\hat{\gamma}_{O}^{(1:V)}$ depends only on $L$. Hence, Eq.~\eqref{eq:optim_sol} is solved only once for each distinct $L$, and the solution is memoized for subsequent draws of the same $L$.
\end{remark}
\begin{algorithm}[t]
\small
\caption{Exploitation mode}
\label{alg:exploitation}
\KwIn{$\vartheta \in \mathbb{R}^{V \times N \times M}$}
\KwOut{$\hat{\gamma}_O \in \mathbb{N}^{N \times V}$}
\For{$s = 1$ \KwTo $V$ \KwSty{in parallel}}{
    $\hat{\gamma}_O^{(s)} \leftarrow \text{Solve Eq.~\eqref{eq:optim_sol} using}~ \textsc{Hungarian}\left(-\log(\vartheta_s)\right)$\;
}
$\hat{\gamma}_O \leftarrow [\hat{\gamma}_O^{(1)}, \hat{\gamma}_O^{(2)}, \ldots, \hat{\gamma}_O^{(V)}]$ \;
\Return $\hat{\gamma}_O$
\end{algorithm}

\paragraph{\textbf{Exploration mode:}}
While the exploitation mode ensures that highly weighted samples are captured, its support is restricted exclusively to optimal assignments for each live-label-set $L$. This restricts sample diversity and risks biasing the sampling process. To address this, the exploration mode iterates through the live labels and assigns each its highest-weight valid measurement or a misdetection. This greedy rule guides $\gamma$ towards high-likelihood regions. With probability $\epsilon$, however, the sampler selects a valid assignment at random, thereby promoting exploration while enabling control over the diversity of the sampled assignments.

Specifically, for each camera, an assignment is chosen greedily with probability $1 - \epsilon$ (selecting the best index among currently available measurements and the misdetection state) or uniformly at random from the available indices with probability $\epsilon$. Consequently, this sampling procedure strictly enforces the positive one-to-one property of Eq.~\eqref{eq:feasible_set}, ensuring that invalid assignment solutions have zero probability of being selected. Sequential assignment under a fixed label order would repeatedly bias the samples toward the same data association, so the exploration mode shuffles the processing order randomly for each camera.
\begin{algorithm}[t]
\small
\caption{Exploration mode: $\epsilon$-greedy}
\label{alg:exploration}
\KwIn{$\vartheta \in \mathbb{R}^{V \times N \times M}, \epsilon$}
\KwOut{$\hat{\gamma}_G \in \mathbb{N}^{N \times V}$}
\For{$s = 1$ \KwTo $V$ \KwSty{in parallel}} {
    $\mathcal{U}^{(s)} \leftarrow \emptyset$ \;
    $\varrho^{(s)} \sim \mathrm{Uniform}(\Pi_N)$ \; 
    \For{$n = 1$ \KwTo $N$} {
        $\ell \leftarrow \ell_{\varrho^{(s)}(n)}$ \;
        $\mathcal{A}_{n}^{(s)} \leftarrow \{0\} \cup \left(\{1:M^{(s)}\} - \mathcal{U}^{(s)}\right)$ \tcp*{Eq.~\eqref{eq:A-n}}
        $u \sim \mathrm{Uniform}(0, 1)$ \;
        \eIf{$u > \epsilon$}{
            $j \leftarrow \hat{j}_{n}^{(s)}$ \tcp*{Eq.~\eqref{eq:gamma-G-hat}}
        }{
            $j \sim \mathrm{Uniform} \big(\mathcal{A}_{n}^{(s)}\big)$ \;
        }
        $\hat{\gamma}_G^{(s)}(\ell) \leftarrow j$ \;
        $\mathcal{U}^{(s)} \leftarrow \mathcal{U}^{(s)} \cup \{j\}$ \tcp*{Eq.~\eqref{eq:U-n}}
    }
}
$\hat{\gamma}_G \leftarrow [\hat{\gamma}_G^{(1)}, \hat{\gamma}_G^{(2)}, \ldots, \hat{\gamma}_G^{(V)}]$ \;
\Return $\hat{\gamma}_G$
\end{algorithm}

For $L = \{\ell_{1:N}\}$ on each camera, this exploration process corresponds to sampling from the distribution:
\begin{equation}
    \label{eq:pi_G}
    \tilde{\pi}_{G}^{(s)}(\gamma^{(s)}|L) = \frac{1}{N!} \sum_{\varrho\in\Pi_{N}}\tilde{\pi}_{G}^{(s)}(\gamma^{(s)}|L,\varrho),
\end{equation}
where $\Pi_N$ is the set of all permutations of $\{1:N\}$, $\varrho$ is drawn uniformly from $\Pi_{N}$, and
\begin{adjustwidth}{-0.85cm}{0cm}
\begin{subequations}
    \begin{align}
        \label{eq:pi-G-subs}
        \tilde{\pi}_{G}^{(s)}(\gamma^{(s)}|L,\varrho)= & \prod_{n=1}^{N}\tilde{\pi}_{G,n}^{(s)}\big(\gamma^{(s)}(\ell_{\varrho(n)})\,\big\vert\,\mathcal{U}_{n}^{(s)}\big);\\
        \tilde{\pi}_{G,n}^{(s)}\big(j^{(s)}\,\big\vert\,\mathcal{U}_{n}^{(s)}\big)= & (1-\epsilon)\delta_{\hat{j}_{n}^{(s)}}\big[j^{(s)}\big]+\epsilon\frac{\boldsymbol{1}_{\mathcal{A}_{n}^{(s)}}\big[j^{(s)}\big]}{|\mathcal{A}_{n}^{(s)}|};\label{eq:pi-G-n}\\
        \hat{j}_{n}^{(s)}= & \arg\max_{j^{(s)}\in\mathcal{A}_{n}^{(s)}}\vartheta_{s}^{(\xi_{-},\ell_{\varrho(n)})}(j^{(s)});\label{eq:gamma-G-hat}\\
        \mathcal{A}_{n}^{(s)}= & \{0\}\cup\left(\{1:M^{(s)}\} - \mathcal{U}_{n}^{(s)}\right);\label{eq:A-n}\\
        \mathcal{U}_{n}^{(s)}= & \bigcup_{n'=1}^{n-1}\{\gamma^{(s)}(\ell_{\varrho(n')})\}.\label{eq:U-n}
    \end{align}
\end{subequations}
\end{adjustwidth}
Each factor of Eq.~\eqref{eq:pi-G-subs} depends on the earlier assignments only through $\mathcal{U}_{n}^{(s)}$, with $\mathcal{U}_{1}^{(s)}=\emptyset$, and sums to one over $j^{(s)}\in\{0:M^{(s)}\}$. Hence, Eq.~\eqref{eq:pi-G-subs} is a distribution on $\Gamma^{(s)}(L)$ for each $\varrho$. By marginalizing out the uniformly drawn permutation $\varrho$, we thus obtain the camera-specific exploration proposal $\tilde{\pi}_{G}^{(s)}(\gamma^{(s)} | L)$ of Eq.~\eqref{eq:pi_G}. We note that $\hat{j}_{n}^{(s)}$ is always well-defined\footnote{We implicitly assume the solution of Eq.~\eqref{eq:gamma-G-hat} is unique or can be enforced by selecting one solution from the solution set.} because the available set $\mathcal{A}_{n}^{(s)}$ inherently contains the misdetection state $\{0\}$. The pseudocode for this mode is provided in Alg.~\ref{alg:exploration}. \textit{These per-camera procedures share no internal state and are executed in parallel}.

Combining the two modes, the full conditional proposal distribution is given by
\begin{equation}
    \label{eq:tildepi_gamma_con_Lgamma}
    \tilde{\pi}(\gamma | L) =\rho \prod_{s=1}^V  \tilde{\pi}^{(s)}_O (\gamma^{(s)}| L) + (1-\rho) \prod_{s=1}^V \tilde{\pi}_{G}^{(s)}(\gamma^{(s)}|L).
\end{equation}
If for every $\gamma\in\Gamma$ and every $\ell\in\mathcal{L}(\xi_{-})\uplus\mathbb{B}$ with $\gamma(\ell)\neq -1_V$, $\bar{\Psi}_{Z}^{(\xi_{-},\ell)}(\gamma(\ell))>0$ implies $\prod_{s=1}^{V}\vartheta_{s}^{(\xi_{-},\ell)}(\gamma^{(s)}(\ell))>0$, then $\tilde{\pi}(\gamma | L)>0$ whenever $\omega_{Z}^{(\xi_{-})}(\gamma | L)>0$. Further, $\check{\pi}(L)>0$ in Eq.~\eqref{eq:tildepi_Lgamma} for all $L\subseteq\mathcal{L}(\xi_{-})\uplus\mathbb{B}$. Thus, the support of $\tilde{\pi}(\gamma)$ in Eq.~\eqref{eq:I_gamma_conditional} contains that of the target distribution in Eq.~\eqref{eq:pi_exact}, which is exactly proportional to the GLMB component weight. Hence, $\tilde{\pi}(\gamma)$ is a valid proposal for sampling GLMB~components.

\subsubsection{Computational complexity}

The exploitation mode invokes the Hungarian algorithm on each of the $V$ per-camera LAPs of size at most $P \times M$, where we assume $P \le M$, as is typical in the presence of clutter and false alarms, incurring a cost of $\mathcal{O}(M^3)$ per LAP and $\mathcal{O}(VM^3)$ per iteration. The exploration mode forms the available set $\mathcal{A}_{n}^{(s)}$ of Eq.~\eqref{eq:A-n} for each live label on each camera, and then either takes its maximizer as per Eq.~\eqref{eq:gamma-G-hat} or draws from it uniformly. Both the set and the selection cost at most $M^{(s)}\!+\!1$ operations, resulting in a cost of $\mathcal{O}(PVM)$ per iteration. Considering both, the total time complexity of the PMV sampler is $\mathcal{O}\big(T V (\rho M^3 + (1-\rho) PM)\big)$. By Remark~\ref{rem:cache}, however, the $V$ LAPs are solved once per distinct $L$ rather than once per iteration, so with $D \le \min(\rho T, 2^P)$ distinct live label sets, the cost is $\mathcal{O}\big(V (D M^3 + (1-\rho) T PM)\big)$.

Relative to the MS-Gibbs sampler with the optimal sampling distribution, whose cost is $\mathcal{O}\big(TP\prod_{s=1}^{V}M^{(s)}\big)$~\cite{Vo2019}, PMV eliminates the exponential factor $\prod_{s=1}^V M^{(s)}$. This makes the computational cost scalable to multi-camera configurations. The MS-Gibbs sampler with the suboptimal sampling distribution instead costs $\mathcal{O}\big(TP\sum_{s=1}^{V}M^{(s)}\big)$. On the exploration side, PMV remains in the same $\mathcal{O}(PVM)$ order as this suboptimal sampler. On the exploitation side, PMV replaces the linear categorical sampling with a cubic Hungarian solve at $\mathcal{O}(M^3)$ per LAP, an additional $\mathcal{O}(M^2/P)$ factor relative to the suboptimal MS-Gibbs cost. This factor is charged once per distinct $L$ rather than once per iteration (Remark~\ref{rem:cache}), whereas MS-Gibbs conditions each iteration on the full previous assignment and has no recurring subproblem to reuse. PMV also benefits from two levels of parallelism that the MS-Gibbs baselines do not exploit, i.e., the $T$ iterations at the outer level and the $V$ per-camera LAPs at the inner level. Given sufficient computational workers, this two-level parallelism can lead to a lower practical runtime.

\section{Experimental Results} \label{sec:exp}

In this section, we conduct a series of experiments to demonstrate the efficacy of the proposed PMV approach. We first outline the datasets and general testing environment in Subsection~\ref{sec:setup}. Subsection~\ref{sec:2d} evaluates the PMV-GLMB tracker for MV-MOT relying on 2D detectors. Following this, Subsection~\ref{sec:re_conf} illustrates the system's robustness under dynamic conditions when cameras are activated or deactivated on-the-fly. Finally, we investigate a special case where MV-MOT is performed with a 3D detector in Subsection~\ref{sec:3d}, benchmarking our approach against state-of-the-art (SOTA) deep learning (DL) methods. 

\subsection{Experimental settings and evaluation} \label{sec:setup}

We use WILDTRACK~(WT)~\cite{Chavdarova2018} and Curtin Multi-Camera~(CMC) datasets~\cite{Ong2022} for our evaluation. The WT dataset is recorded by 7 cameras observing a crowded outdoor pedestrian area with substantially different field of views (FoVs) and only partial overlap, as illustrated in Fig.~\ref{fig:demo}. The combination of high pedestrian density and wide FoV variation induces frequent inter-object occlusions and misdetections, which makes the MV data association problem particularly demanding. WT provides only the 2D ground-plane positions of the objects. To complement the evaluation with 3D trajectories, we additionally use the CMC dataset, which is recorded by 4 cameras and provides the 3D position together with the width, length, and height of each object. CMC comprises five sequences (CMC~1–5) of increasing object density and tracking difficulty. In particular, CMC~4 and CMC~5 include jumping and falling subjects, which enables an evaluation under multi-state objects.

We use CLEAR-MOT performance measures to evaluate the performance of the trackers. The measures are computed using the \texttt{py-motmetrics} toolbox~\cite{pymotmetrics}, e.g., identification F1 score (IDF1), MOT accuracy (MOTA), the numbers of mostly tracked objects (MT), partially tracked objects (PT), mostly lost objects (ML), false positives (FP), false negatives (FN), and ID switches (IDs). In addition, the optimal subpattern assignment-(2) ($\mathrm{OSPA}^{(2)}$)~\cite{Nguyen2023} metric is also reported. For 2D ground-plane evaluation on WT, Euclidean distance is used as the base distance with a threshold of $1$~meter. For the 3D evaluation on CMC, the generalized intersection over union (GIoU) distance between 3D bounding boxes (i.e., normalized to $[0,1]$) is used as the base distance with a threshold of $0.5$, which reflects the smaller indoor environment. The $\mathrm{OSPA}^{(2)}$ cut-off is set to $1$ in all cases. 

All experiments run on a workstation with an Intel Xeon W-3245 CPU (16 cores), 192~GB of RAM, and running Ubuntu~22.04.5 LTS. The runtime is reported in frames per second (FPS), defined as the total number of frames divided by the corresponding tracking time. For probabilistic methods, each configuration is evaluated over 100 Monte Carlo (MC) trials, and we report the mean and the standard deviation (in parentheses) of each performance criterion. The proposed PMV sampler and the MS-GLMB filter are implemented in C++ with OpenMP for parallelization. 

To compare the degree of sample diversity of the proposed PMV sampler versus the MS-Gibbs sampler for SOTA LRFS-based MV-MOT filters, we evaluate the diversity of the generated assignment solutions using two complementary criteria, i.e., the number of unique solutions generated by the samplers and the dissimilarity among those solutions. The first criterion is
\begin{equation}
    \label{eq:num_unique}
    U = \sum_{\xi_-}
    \left| \big\{ \gamma^{(t)} | \xi_- : t \in \{1:T^{(\xi_-)}\} \big\} \right|.
\end{equation}
While $U$ quantifies the number of distinct components, it does not reflect the degree of variation between them. To characterize the diversity among generated solutions, we additionally consider the normalized pairwise difference between two solutions indexed by $i,j \in \{1:T^{(\xi_-)}\}$,
\begin{equation}
    \label{eq:pairwise_diff}
    \beta_{i,j}^{(\xi_-)} =
    \frac{1}{PV}
    \sum_{n=1}^{P} \sum_{s=1}^{V}
    \left(1 - \delta_{\gamma^{(s,i)} (\ell_n) | \xi_-}\!\left[\gamma^{(s,j)} (\ell_n) | \xi_-\right]\right).
\end{equation}
The corresponding per-frame mean pairwise difference is computed as
\begin{equation}
    \label{eq:per_ts_mean}
    \bar{\beta} =
    \frac{\sum_{\xi_-} \sum_{1 \leq i < j \leq T^{(\xi_-)}} \beta_{i,j}^{(\xi_-)}}
         {\sum_{\xi_-} \binom{T^{(\xi_-)}}{2}},
\end{equation}
where the denominator $\sum_{\xi_-} \binom{T^{(\xi_-)}}{2} = \sum_{\xi_-} \frac{T^{(\xi_-)}\!\left(T^{(\xi_-)}-1\right)}{2}$ denotes the total number of distinct unordered pairs aggregated over all parents $\xi_-$. To summarize the diversity statistics over an entire sequence of $K$ frames, we report the empirical cumulative distribution function (CDF) of $\{\bar{\beta}_k\}_{k=1}^{K}$, i.e.,
\begin{equation}
    \label{eq:ts_mean_cdf}
    \Phi(\tau) =
    \frac{1}{K} \sum_{k=1}^{K}
    \mathbf{1}\!\left(\bar{\beta}_k \leq \tau\right),
    \qquad \tau \in [0, 1].
\end{equation}

\subsection{MV-MOT with 2D detection} \label{sec:2d}

In this subsection, we conduct the experiment to evaluate the performance of our proposed PMV-GLMB tracker with 2D detectors on CMC and WT datasets.
\begin{table}[t]
\centering
\caption{Performance of the 2D monocular detectors used in this work on the WT and CMC sequences. Detection performance scores for YOLO26~\cite{yolo26}, CSTrack~\cite{Liang2022}, and FairMOT~\cite{Zhang2021} are computed at IoU $\geq$ 0.5 and averaged across all cameras.}
\label{tab:detector}
\fontsize{7}{8}\selectfont
\renewcommand{\arraystretch}{1.5}
\begin{tabular}{llllll} 
\toprule
Detector & Seq. & MODA$\uparrow$ & MODP$\uparrow$ & Precision$\uparrow$ & Recall$\uparrow$ \\ 
\hline
YOLO26 & WT & 45.46 & 71.07 & 79.76 & 62.16 \\ 
\hline
\multirow{6}{*}{CSTrack} & WT & 35.28 & 66.19 & 68.22 & 69.54 \\ 
 & CMC 1 & 97.30 & 83.04 & 98.54 & 98.78 \\ 
 & CMC 2 & 86.90 & 83.51 & 98.79 & 87.98 \\ 
 & CMC 3 & 85.37 & 80.04 & 97.77 & 87.37 \\ 
 & CMC 4 & 98.20 & 94.39 & 99.50 & 98.70 \\ 
 & CMC 5 & 82.19 & 82.11 & 97.30 & 84.54 \\ 
\hline
FairMOT & WT & 43.89 & 66.88 & 74.67 & 66.75 \\ 
\bottomrule
\end{tabular}
\end{table}

\subsubsection{Parameter settings and 2D detectors}

The detection consist of sets of 2D bounding boxes from multiple camera views. For 2D monocular detection, we use YOLO26~\cite{yolo26}, CSTrack~\cite{Liang2022}, and FairMOT~\cite{Zhang2021}, all of which produce per-camera 2D bounding boxes. CSTrack and FairMOT additionally output re-ID appearance features for re-identification, \textit{but these features are not exploited by our tracker}. Since each detector operates independently on each camera view, no cross-view information is used at the detection stage, and all MV fusion is carried out by the MV-MOT tracker. The detection performance of these detectors, evaluated following~\cite{Nguyen2023} in terms of multi-object detection accuracy (MODA), multi-object detection precision (MODP), precision, and recall, is summarized in Table~\ref{tab:detector}. All 2D detectors obtain relatively low MODA scores on WT, which reflects the difficulty of monocular detection under the severe occlusions and wide variation in FoV in this dataset. By contrast, on the CMC sequences, CSTrack reaches a MODA above $82\%$ on every sequence and exceeds $97\%$ on CMC~1 and CMC~4, where the object density is lower and the camera viewpoints are more favorable.

For the 3D multi-object dynamic model, we use the following set of parameters, following~\cite{Linh2024}. Specifically, the dynamic noise variance is set to $\upsilon^{(\zeta)} = [0.0012$, $0.0012$, $0.0012]^\top$ for the CMC dataset and $\upsilon^{(\zeta)} = [0.0225$, $0.0225$, $0.0225]^\top$ for the WT dataset, while the extent noise variance is $\upsilon^{(\iota)} = [0.0036$, $0.0036$, $0.0004]^\top$ for both. For multi-state objects, the variance on the logarithmic extents is $v^{(z_w, z_h)} = [0.00995, 0.0025]^\top$ in the standing state and $[0.0025, 0.00995]^\top$ in the fallen state, while the variance on the bounding box center is $v^{(z_c)} = [400, 400]^\top$ regardless of state. The Poisson clutter rate is fixed to $\lambda_c^{(s)} = 5$ for all cameras, and the sampling period $\mathcal{T}$ is set to the frame interval of each sequence. For the PMV sampler, the exploitation-exploration ratio is set to $\rho = 0.5$ and the $\epsilon$-greedy parameter to $\epsilon = 0.01$. The adaptive birth scheme of~\cite{Linh2024} is used to initialize newly entering objects. For the other methods, we keep their default~settings.
\begin{table*}
\centering
\caption{Tracking performance (in 2D ground-plane) on the WT dataset with 2D monocular detectors. Results show the mean of 100 MC trials (standard deviations in parentheses). The best results for each detector are highlighted in \textbf{bold}.}
\label{tab:WT_pef}
\fontsize{7}{8}\selectfont
\setlength{\tabcolsep}{2pt}
\renewcommand{\arraystretch}{1.5}
\begin{tabular}{m{0.09\linewidth}m{0.12\linewidth}m{0.05\linewidth}m{0.05\linewidth}m{0.05\linewidth}m{0.05\linewidth}m{0.06\linewidth}m{0.05\linewidth}m{0.09\linewidth}m{0.09\linewidth}m{0.09\linewidth}m{0.09\linewidth}} 
\toprule
Detector & Tracker & MT$\uparrow$ & PT$\downarrow$ & ML$\downarrow$ & FP$\downarrow$ & FN$\downarrow$ & IDs$\downarrow$ & MOTA$\uparrow$ & IDF1$\uparrow$ & OSPA$^{(2)}\!\downarrow$ & FPS$\uparrow$ \\ 
\hline 

\multirow{4}{0.09\linewidth}{YOLO26} & Ours & 71 & 145 & \textbf{97} & \textbf{648} & 3392 & \textbf{215} & \textbf{55.3 (0.77)} & \textbf{67.4 (1.00)} & \textbf{0.74 (0.01)} & \textbf{53.22 (1.28)} \\ 
 
 & MV-GLMB-AB~\cite{Linh2024} & 72 & 145 & \textbf{97} & 940 & \textbf{3333} & 260 & 52.4 (0.96) & 56.3 (1.90) & 0.78 (0.01) & 0.75 (0.04) \\ 
 
 & MV-LMB-AB~\cite{Dat2024} & 64 & 149 & 100 & 712 & 3565 & 260 & 52.3 (0.99) & 58.1 (1.72) & 0.77 (0.01) & 6.88 (0.20) \\ 
 
 & MS-GLMB~\cite{Vo2019} & \textbf{77} & \textbf{127} & 109 & 1614 & 3520 & 329 & 42.6 (2.31) & 50.2 (2.43) & 0.81 (0.01) & 9.12 (0.19) \\
\hline 

\multirow{4}{0.09\linewidth}{CSTrack} & Ours & \textbf{95} & 145 & \textbf{73} & 2617 & \textbf{2750} & 282 & 40.7 (2.30) & \textbf{62.1 (1.67)} & \textbf{0.75 (0.01)} & \textbf{18.62 (0.28)} \\ 
 & MV-GLMB-AB & 93 & 144 & 76 & 3389 & 2836 & 316 & 31.3 (3.00) & 52.2 (2.25) & 0.81 (0.01) & 0.12 (0.00) \\ 

 & MV-LMB-AB & 89 & 146 & 78 & \textbf{2124} & 2930 & \textbf{227} & \textbf{44.1 (1.78)} & 59.5 (1.78) & 0.78 (0.01) & 1.85 (0.05) \\ 

 & MS-GLMB & 70 & \textbf{136} & 107 & 3367 & 3520 & 365 & 23.8 (3.66) & 42.3 (2.45) & 0.86 (0.01) & 5.76 (0.11)\\
\hline 

\multirow{4}{0.09\linewidth}{FairMOT} & Ours & \textbf{116} & 131 & \textbf{66} & 1280 & \textbf{2434} & \textbf{213} & \textbf{58.7 (1.19)} & \textbf{70.4 (0.99)} & \textbf{0.69 (0.01)} & \textbf{32.17 (0.60)} \\ 

 & MV-GLMB-AB & 103 & 134 & 76 & 1724 & 2673 & 235 & 51.3 (1.74) & 62.8 (2.25) & 0.75 (0.01) & 0.35 (0.02) \\ 

 & MV-LMB-AB & 96 & 134 & 83 & \textbf{1212} & 2859 & 227 & 54.8 (1.14) & 64.4 (1.59) & 0.74 (0.01) & 4.38 (0.10) \\ 

 & MS-GLMB & 83 & \textbf{122} & 107 & 2142 & 3384 & 290 & 38.9 (3.49) & 49.2 (2.55) & 0.81 (0.01) & 7.89 (0.16) \\
\bottomrule
\end{tabular}
\end{table*}

\begin{table*}
\centering
\caption{Tracking performance (in 3D ellipsoids) on the CMC sequences with the 2D monocular CSTrack detector. Results show the mean of 100 MC trials (standard deviations in parentheses). The best results for each sequence are highlighted in \textbf{bold}.}
\label{tab:cmc_perf}
\fontsize{7}{8}\selectfont
\setlength{\tabcolsep}{2pt}
\renewcommand{\arraystretch}{1.5}
\begin{tabular}{m{0.09\linewidth}m{0.12\linewidth}m{0.05\linewidth}m{0.05\linewidth}m{0.05\linewidth}m{0.05\linewidth}m{0.06\linewidth}m{0.05\linewidth}m{0.09\linewidth}m{0.09\linewidth}m{0.09\linewidth}m{0.09\linewidth}} 
\toprule
Sequence & Tracker & MT$\uparrow$ & PT$\downarrow$ & ML$\downarrow$ & FP$\downarrow$ & FN$\downarrow$ & IDs$\downarrow$ & MOTA$\uparrow$ & IDF1$\uparrow$ & OSPA$^{(2)}\!\downarrow$ & FPS$\uparrow$ \\ 
\hline 

\multirow{4}{\linewidth}{CMC 1} & Ours & \textbf{3} & \textbf{3} & \textbf{0} & \textbf{0} & 4 & \textbf{0} & 99.4 (0.04) & 99.7 (0.02) & \textbf{0.30 (0.00)} & 144.71 (4.04) \\

 & MV-GLMB-AB & \textbf{3} & \textbf{3} & \textbf{0} & \textbf{0} & 4 & \textbf{0} & \textbf{99.4 (0.00)} & \textbf{99.7 (0.00)} & \textbf{0.30 (0.00)} & 22.57 (0.75) \\

 & MV-LMB-AB & \textbf{3} & \textbf{3} & \textbf{0} & 1 & 5 & \textbf{0} & 99.1 (0.00) & 99.5 (0.00) & \textbf{0.30 (0.00)} & \textbf{163.28 (1.10)} \\ 

 & MS-GLMB & \textbf{3} & \textbf{3} & \textbf{0} & 4 & \textbf{0} & 1 & 99.2 (0.05) & 97.9 (2.00) & 0.49 (0.03) & 26.53 (0.29) \\
\hline 

\multirow{4}{\linewidth}{CMC 2} & Ours & \textbf{10} & \textbf{0} & \textbf{1} & \textbf{3} & 44 & \textbf{0} & \textbf{97.7 (0.28)} & \textbf{98.7 (0.68)} & \textbf{0.38 (0.00)} & \textbf{52.40 (1.51)} \\

 & MV-GLMB-AB & \textbf{10} & \textbf{0} & \textbf{1} & 20 & 36 & 6 & 97.0 (1.51) & 89.6 (6.04) & 0.41 (0.03) & 8.91 (0.17) \\

 & MV-LMB-AB & \textbf{10} & \textbf{0} & \textbf{1} & 37 & 46 & 10 & 95.5 (2.62) & 83.0 (8.66) & 0.46 (0.05) & 40.06 (0.90) \\

 & MS-GLMB & \textbf{10} & \textbf{0} & \textbf{1} & 65 & \textbf{32} & 51 & 92.9 (1.55) & 63.3 (5.68) & 0.85 (0.03) & 29.36 (0.33) \\
\hline 

\multirow{4}{\linewidth}{CMC 3} & Ours & \textbf{15} & \textbf{0} & \textbf{0} & \textbf{27} & 102 & \textbf{5} & \textbf{95.3 (0.34)} & \textbf{92.0 (4.07)} & \textbf{0.40 (0.03)} & \textbf{45.51 (1.42)} \\ 

 & MV-GLMB-AB & \textbf{15} & \textbf{0} & \textbf{0} & 54 & \textbf{100} & 16 & 94.0 (0.71) & 79.1 (4.81) & 0.44 (0.03) & 4.90 (0.09) \\ 

 & MV-LMB-AB & \textbf{15} & \textbf{0} & \textbf{0} & 91 & 117 & 16 & 92.1 (1.86) & 79.3 (6.12) & 0.45 (0.04) & 25.55 (0.45) \\

 & MS-GLMB & \textbf{15} & \textbf{0} & \textbf{0} & 187 & 132 & 96 & 85.3 (2.21) & 54.3 (4.20) & 0.88 (0.02) & 22.25 (0.25) \\
\hline 

\multirow{4}{\linewidth}{CMC 4} & Ours & \textbf{3} & \textbf{3} & \textbf{0} & 1 & 7 & \textbf{0} & \textbf{98.0 (0.05)} & 98.8 (1.65) & 0.24 (0.04) & 33.37 (1.57) \\ 

 & MV-GLMB-AB & \textbf{3} & \textbf{3} & \textbf{0} & \textbf{0} & 9 & \textbf{0} & 97.6 (0.26) & \textbf{98.8 (0.15)} & \textbf{0.24 (0.00)} & 4.39 (0.60) \\ 

 & MV-LMB-AB & \textbf{3} & \textbf{3} & \textbf{0} & \textbf{0} & 14 & 1 & 96.3 (0.00) & 87.2 (0.03) & 0.50 (0.00) & \textbf{89.72 (1.19)} \\

 & MS-GLMB & \textbf{3} & \textbf{3} & \textbf{0} & 7 & \textbf{6} & 7 & 95.2 (1.58) & 87.4 (9.18) & 0.76 (0.06) & 4.04 (0.13) \\
\hline 

\multirow{4}{\linewidth}{CMC 5} & Ours & \textbf{7} & \textbf{0} & \textbf{0} & 81 & \textbf{100} & \textbf{17} & \textbf{94.7 (0.57)} & \textbf{65.6 (3.96)} & \textbf{0.73 (0.03)} & \textbf{29.33 (0.93)} \\ 

 & MV-GLMB-AB & 6 & 1 & \textbf{0} & 82 & 332 & 31 & 88.1 (0.49) & 45.7 (3.29) & 0.90 (0.01) & 3.40 (0.10) \\ 

 & MV-LMB-AB & 6 & 1 & \textbf{0} & \textbf{77} & 403 & 40 & 86.0 (0.65) & 37.9 (1.61) & 0.94 (0.00) & 27.60 (0.31) \\

 & MS-GLMB & \textbf{7} & \textbf{0} & \textbf{0} & 117 & 169 & 87 & 90.0 (0.83) & 39.9 (3.55) & 0.97 (0.00) & 1.88 (0.02) \\
\bottomrule
\end{tabular}
\end{table*}

We benchmark the PMV-GLMB tracker versus several LRFS-based baselines, i.e., MS-GLMB~\cite{Vo2019} with the suboptimal MS-Gibbs sampler, MV-GLMB-AB~\cite{Linh2024}, and MV-LMB-AB~\cite{Dat2024}. The latter two additionally exploit re-ID appearance features for re-identification. The evaluation is conducted on the WT dataset with three 2D detectors (i.e., YOLO26, CSTrack, and FairMOT) and on the five CMC sequences with the CSTrack detector.

\subsubsection{Tracking performance}
\begin{figure*}
    \centering
    \begin{subfigure}[t]{\textwidth}
         \centering
         \includegraphics[width=\textwidth]{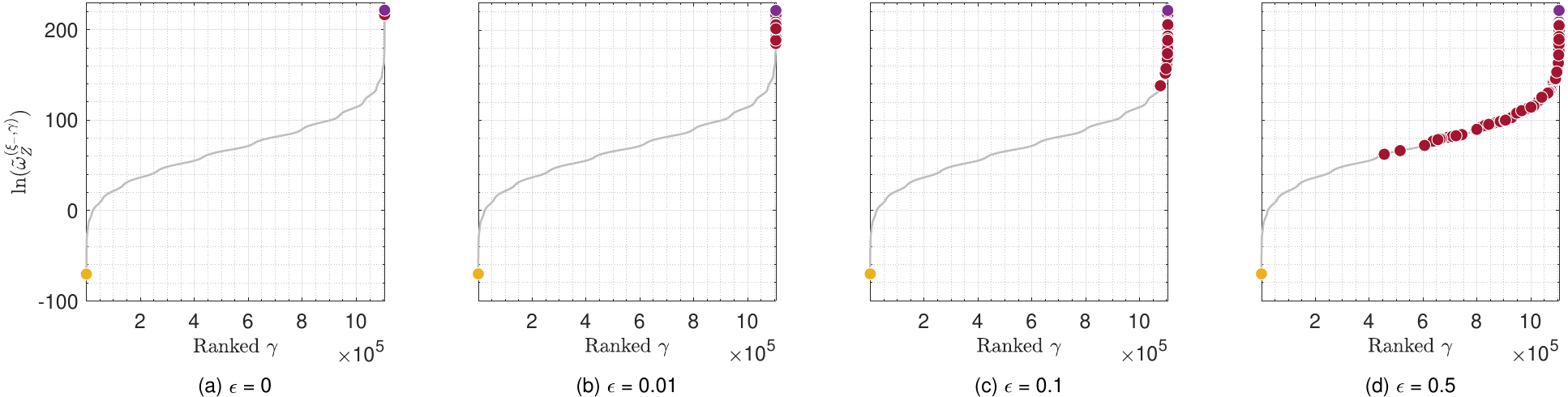}
     \end{subfigure}
     \hfill
     \begin{subfigure}[t]{.9\textwidth}
         \centering
         \includegraphics[width=\textwidth]{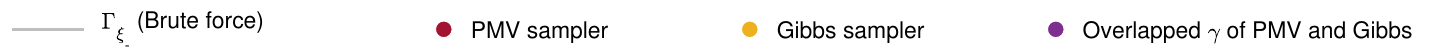}
     \end{subfigure}
     \hfill
    \caption{Feasible assignment space of a parent $\xi_-$ at frame 30 of CMC~3, comprising $|\Gamma_{\xi_-}| = 1{,}105{,}425$ valid assignment solutions for $P = 5$ objects (via brute force). The gray curve is the log-weight of every $\gamma$ in $\Gamma_{\xi_-}$, sorted in ascending order, overlaid with the unique $\gamma$ generated by the PMV and Gibbs~\cite{Linh2024} samplers for four values of $\epsilon$. Purple markers indicate assignment solutions produced by both. Both samplers use the same budget of $T = 2{,}000$ iterations.}
    \label{fig:epsilon}
\end{figure*}
\begin{figure*}
     \centering
     \begin{subfigure}[t]{.47\textwidth}
         \centering
         \includegraphics[width=\textwidth]{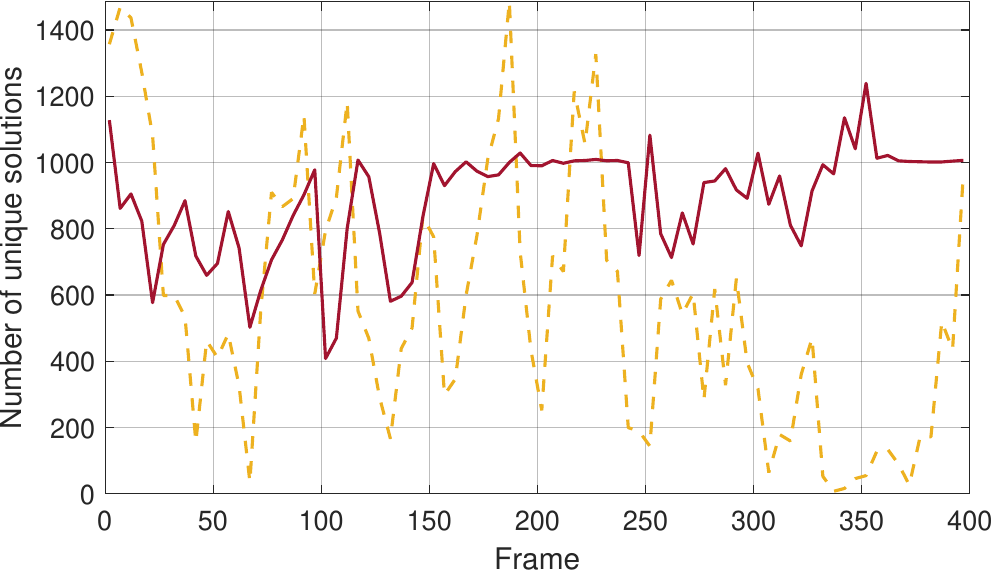}
         \caption{WT: mean $U_k$ of the PMV and Gibbs samplers are 887.2 and 563.3, respectively.}
         \label{fig:num_soln_WT}
     \end{subfigure}
     \hfill
     \begin{subfigure}[t]{.47\textwidth}
         \centering
         \includegraphics[width=\textwidth]{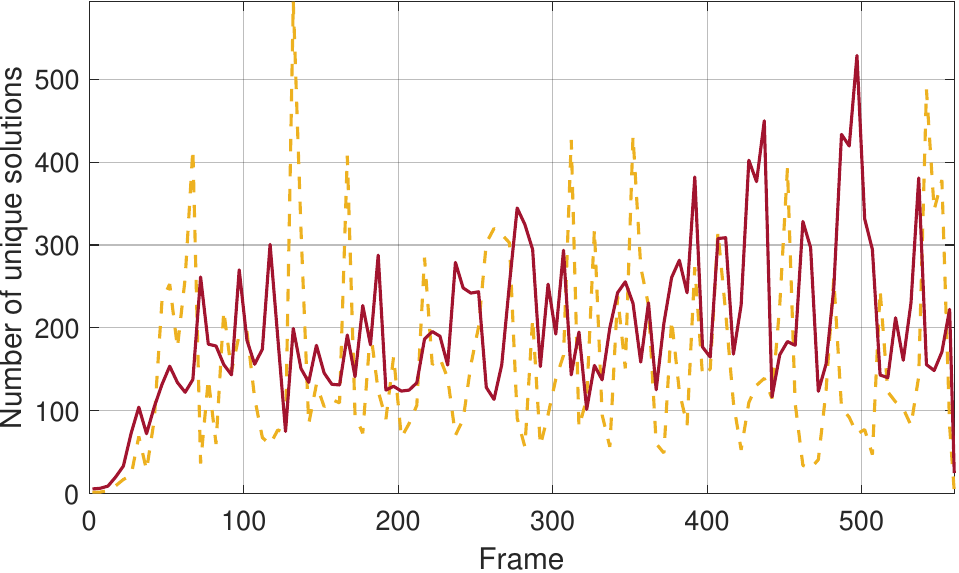}
         \caption{CMC 5: mean $U_k$ of the PMV and Gibbs samplers are 198.5 and 156.4, respectively.}
         \label{fig:num_soln_CMC_5}
     \end{subfigure}
     \hfill
     \begin{subfigure}[t]{.47\textwidth}
         \centering
         \includegraphics[width=\textwidth]{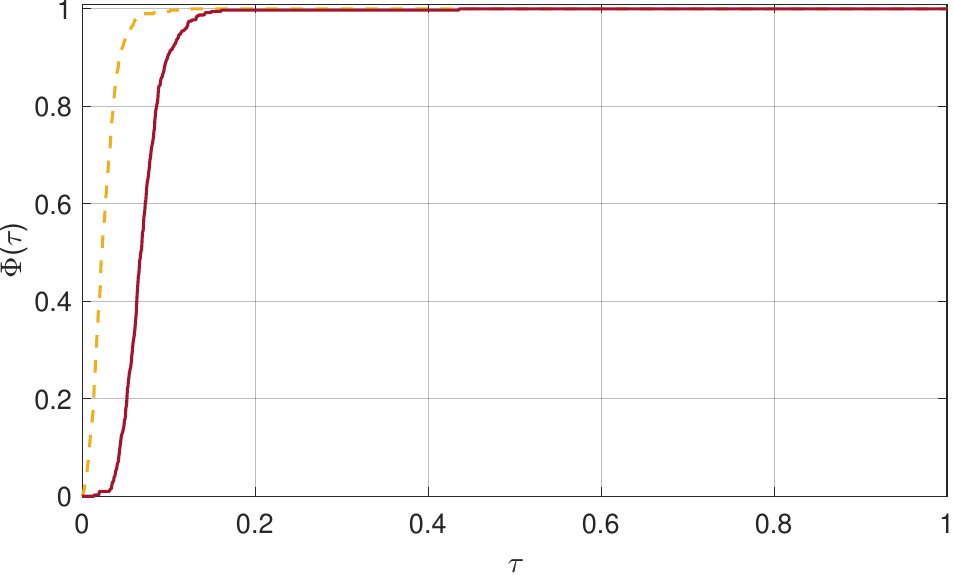}
         \caption{WT: mean $\bar{\beta}_k$ of the PMV and Gibbs samplers are 0.071 and 0.025, respectively.}
         \label{fig:div_WT}
     \end{subfigure}
     \hfill
     \begin{subfigure}[t]{.47\textwidth}
         \centering
         \includegraphics[width=\textwidth]{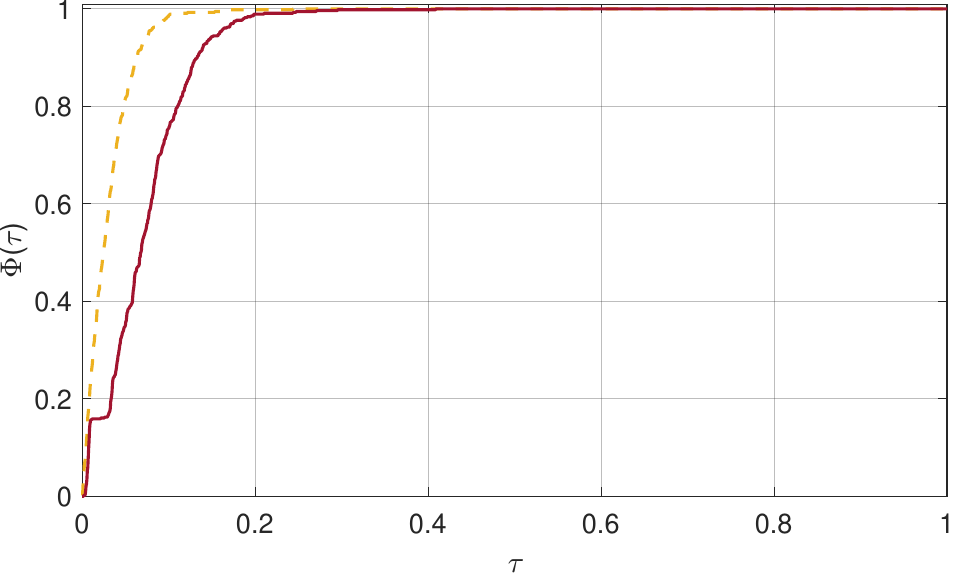}
         \caption{CMC 5: mean $\bar{\beta}_k$ of the PMV and Gibbs samplers are 0.072 and 0.03, respectively.}
         \label{fig:div_CMC_5}
     \end{subfigure}
     \begin{subfigure}[t]{.5\textwidth}
         \centering
         \includegraphics[width=\textwidth]{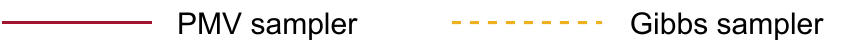}
     \end{subfigure}
    \caption{Diversity of assignment solutions produced by the proposed PMV and the suboptimal Gibbs~\cite{Linh2024} samplers with 2D monocular detections (WT with FairMOT and CMC~5 with CSTrack). Top row: number of unique solutions $U_k$ per frame, averaged over five consecutive frames. Bottom row: empirical CDF $\Phi(\tau)$ of the per-frame mean pairwise difference $\bar{\beta}_k$. The total number of iterations per frame is $T=2{,}000$ for both sequences.}
    \label{fig:soln}
\end{figure*}

Table~\ref{tab:WT_pef} reports the tracking performance on the WT dataset, where MV association is particularly challenging due to wide FoV variations and frequent occlusions (e.g., Fig.~\ref{fig:demo}). Across all three detectors, the proposed PMV-GLMB tracker achieves the highest IDF1 and $\mathrm{OSPA}^{(2)}$ scores, and the highest MOTA with the YOLO26 and FairMOT detectors. With YOLO26, PMV improves MOTA over MV-GLMB-AB and MV-LMB-AB by about $2.9\%$ and $3.0\%$, respectively, and over MS-GLMB by more than $12\%$. The IDF1 improvement is larger, with PMV reaching $67.4\%$ against $56.3\%$ for MV-GLMB-AB and $50.2\%$ for MS-GLMB. With CSTrack, which yields the lowest MODA on WT (see Table~\ref{tab:detector}), PMV still outperforms the baselines on IDF1 ($62.1$ vs.\ $52.2$, $59.5$, and $42.3\%$) and $\mathrm{OSPA}^{(2)}$ ($0.75$ vs.\ $0.81$, $0.78$, and $0.86$). On this detector, MV-LMB-AB attains the highest MOTA ($44.1\%$ vs.\ $40.7\%$ for PMV), mainly owing to its lower FP count. With FairMOT, PMV attains a MOTA of $58.7\%$, an IDF1 of $70.4\%$, and an $\mathrm{OSPA}^{(2)}$ of $0.69$, the best overall figures in Table~\ref{tab:WT_pef}. In terms of computational efficiency, the PMV-GLMB tracker is one to two orders of magnitude faster than MV-GLMB-AB and MV-LMB-AB across all detectors, e.g., $32.17$~FPS vs.\ $0.35$ and $4.38$~FPS with FairMOT. Compared with MS-GLMB, PMV also achieves higher throughput (e.g., $18.62$ vs.\ $5.76$~FPS with CSTrack) despite producing far more accurate results. These results confirm that the two-level parallelism of PMV translates into runtime speedups in~practice.

Table~\ref{tab:cmc_perf} reports the tracking performance on the five CMC sequences, where the estimated trajectories are 3D ellipsoids. On CMC~1, where the object density is low and the detector quality is high, all four trackers reach close to perfect MOTA and IDF1 (above $99\%$), and PMV matches MV-GLMB-AB, which performs best among the baselines, while running about $6.4$ times faster. As the difficulty increases on CMC~2 and CMC~3, the gap between PMV and the baselines widens. On CMC~3, PMV achieves an IDF1 of $92\%$, surpassing MV-GLMB-AB by roughly $13\%$ and MS-GLMB by nearly $38\%$, while also yielding the lowest FP, IDs, and $\mathrm{OSPA}^{(2)}$ values. CMC~4 and CMC~5 are the two most challenging sequences, as they involve multi-state objects in standing and fallen poses. On CMC~4, PMV attains the highest MOTA ($98\%$) with an IDF1 of $98.8\%$, on par with MV-GLMB-AB. On CMC~5, which combines high object density with frequent pose changes, the baselines exhibit a clear drop in IDF1, falling to $45.7\%$ for MV-GLMB-AB, $39.9\%$ for MS-GLMB, and $37.9\%$ for MV-LMB-AB. In contrast, PMV maintains a much higher IDF1 of $65.6\%$, and also attains the highest MOTA ($94.7\%$), together with the lowest FN, IDs, and $\mathrm{OSPA}^{(2)}$ values on this sequence. Overall, PMV delivers the most balanced performance across the three error sources (i.e., FP, FN, IDs) on all five CMC sequences. In terms of runtime, the PMV-GLMB tracker consistently runs faster than both MV-GLMB-AB and MS-GLMB across all five CMC sequences. The speed-up over MV-GLMB-AB ranges from about 3.6 to 9.3 times. The comparison with MV-LMB-AB depends on the sequence. On the sparse sequences CMC~1 and CMC~4, our tracker is slower (the number of objects is small, so the overhead of thread management outweighs the benefit of parallel execution). On CMC~5, the two trackers achieve comparable runtime, i.e., 29.33 and 27.6 FPS, respectively, while our tracker delivers substantially higher tracking~accuracy.

In summary, \textit{the PMV-GLMB tracker improves both tracking accuracy and runtime over the LRFS-based baselines. The improvement holds across the 2D detectors, the object density, and the multi-state objects of the two datasets.} Subsection~\ref{sec:3d_div} shows that these results are consistent with the diverse generating strategy of our proposed PMV~sampler.

\subsubsection{Assignment diversity analysis} \label{sec:3d_div}

The accuracy gains in Tables~\ref{tab:WT_pef} and~\ref{tab:cmc_perf} were attributed to the ability of PMV to sample significant and diverse assignment solutions. We examine these two properties successively, in both cases comparing PMV against the suboptimal MS-Gibbs sampler of~\cite{Linh2024}. The significance is studied on a single parent component by enumerating all its valid assignments, which also reveals the effect of the exploration parameter $\epsilon$. The diversity is then studied by counting the number of unique solutions and their dissimilarity across all parent components for the entire sequence.

Fig.~\ref{fig:epsilon} shows the feasible assignment space for a parent component with $P=5$ objects at frame 30 of CMC~3. The space contains $|\Gamma_{\xi_-}|=1{,}105{,}425$ valid solutions, from which PMV and Gibbs sample using the same budget of $T=2{,}000$ iterations. Both samplers generate the highest-weight assignment $\gamma$. After reaching the optimum, however, the Gibbs sampler repeatedly revisits only between this optimum and its initialization, in which every object is assigned a misdetection, producing just two unique assignments even after $2{,}000$ iterations. PMV instead generates $2$, $36$, $228$, and $981$ unique $\gamma$ as $\epsilon$ increases through $0$, $0.01$, $0.1$, and $0.5$, respectively. Even at $\epsilon\!=\!0$, PMV returns a second significant assignment beyond the optimum, demonstrating that the randomized object ordering of the exploration mode alone already diversifies the samples. For a small $\epsilon$, these $\gamma$ remain in the high-weight region of $\Gamma_{\xi_-}$, whereas from $\epsilon=0.1$ onward a growing share lies in the low-weight region and therefore has a low posterior weight. Propagating these low-weight components through the GLMB update in Eq.~\eqref{eq:update_glmb} increases the computational cost while contributing little to the posterior density. These observations motivate our choice of $\epsilon=0.01$ for all experiments, as it improves assignment diversity while keeping all sampled solutions within the significant~region.

Fig.~\ref{fig:soln} shows the diversity over entire sequences on the two most challenging settings identified above, i.e., WT with FairMOT and CMC~5 with CSTrack, with both samplers run under the same budget of $T = 2{,}000$ iterations per frame. The top row shows that PMV maintains a relatively stable $U_k$ across the sequences, whereas the Gibbs sampler exhibits several noticeable drops. The mean $U_k$ produced by PMV is approximately $57\%$ higher on WT and $27\%$ higher on CMC~5 than that of Gibbs. The difference is particularly visible between frames 300 and 370 of WT, where the Gibbs sampler collapses to a small subset of dominant assignments while PMV continues to explore a broader set of $\gamma$. The empirical CDFs of $\bar{\beta}_k$ in the bottom row confirm that the additional solutions are not near duplicates, as the PMV curve stays below the Gibbs curve over $\tau \in [0, 0.2]$ on WT and $\tau \in [0, 0.25]$ on CMC~5, so that large pairwise dissimilarities occur more frequently under PMV, and the mean $\bar{\beta}_k$ of PMV is approximately $2.8$ and $2.4$ times larger than that of Gibbs on WT and CMC~5, respectively. These results show that PMV sustains diversity across frames, avoiding the premature concentration that propagates errors and discards correct associations, which substantiates the accuracy gains in Tables~\ref{tab:WT_pef} and~\ref{tab:cmc_perf}.

\subsection{Online camera re-configuration} \label{sec:re_conf}

\begin{figure}
    \centering
    \includegraphics[width=\linewidth]{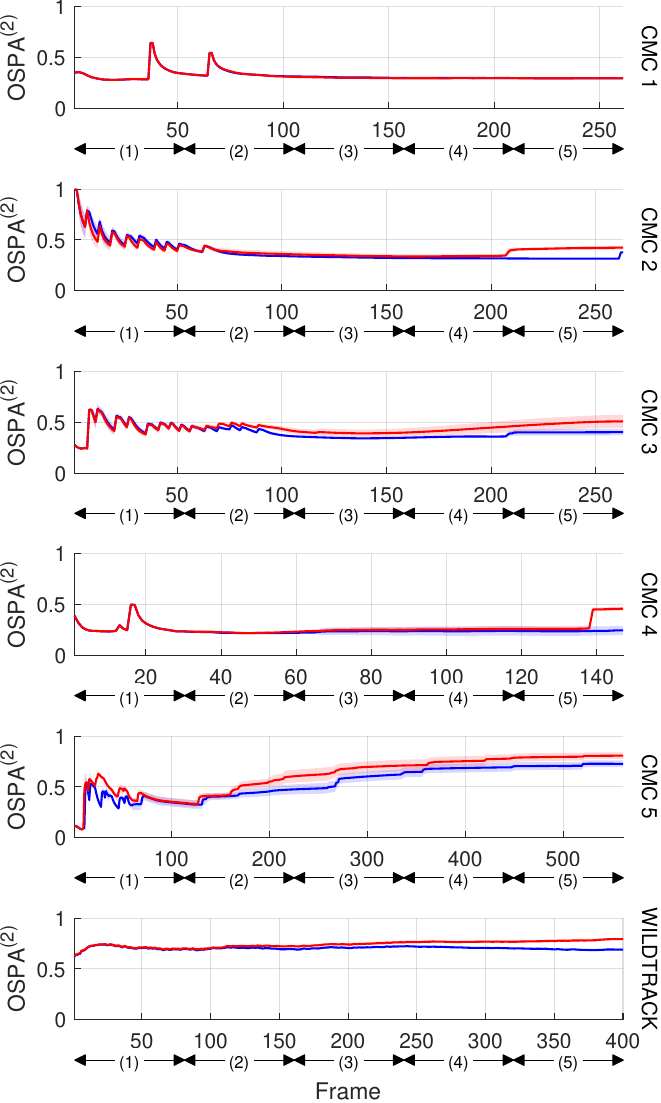}
    \includegraphics[width=.8\linewidth]{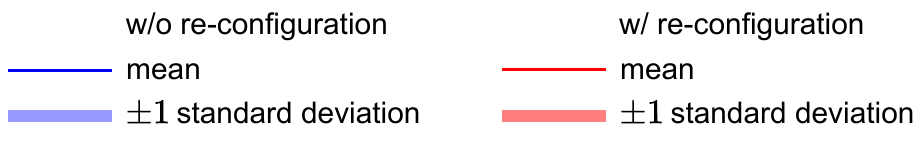}
    \caption{$\mathrm{OSPA}^{(2)}$ over time of the PMV-GLMB tracker on the five CMC sequences and the WT sequence.}
    \label{fig:ospa_reconfig}
\end{figure}
\begin{figure*}[!t]
  \centering
  \includegraphics[width=\linewidth]{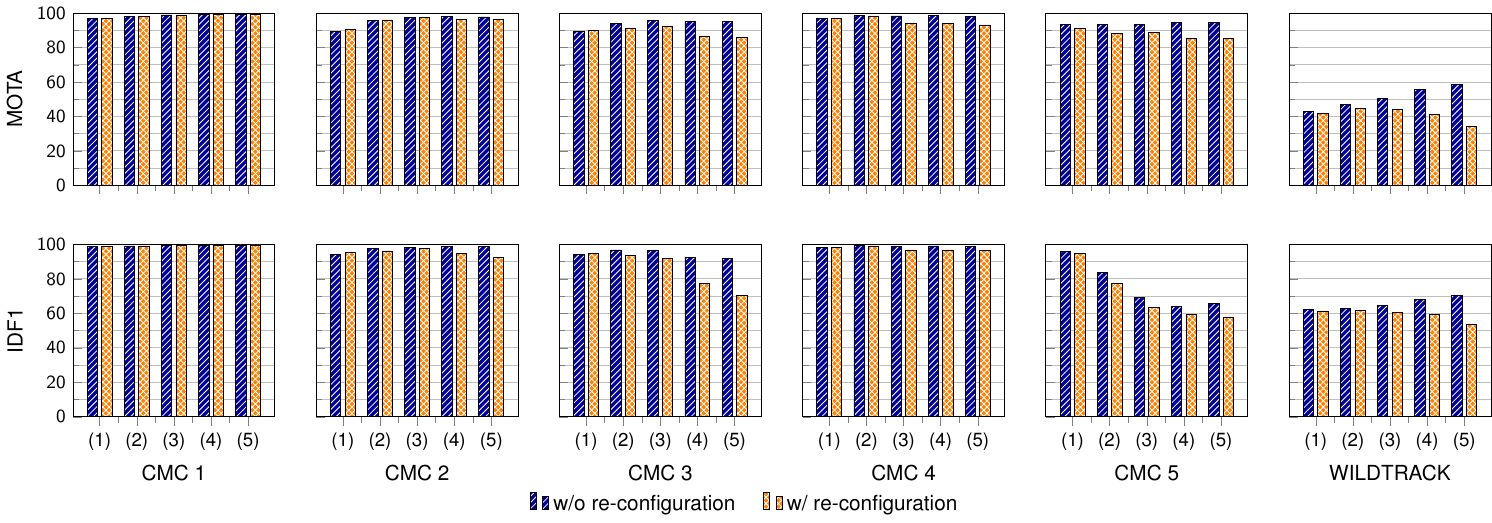}
  \caption{Tracking accuracy of PMV-GLMB tracker without (w/o) and with (w/) re-configuration from segment (1) to (5). The CMC (with CSTrack) and WT (with FairMOT) sequences are evaluated in the 3D ellipsoids and 2D ground-plane, respectively. CLEAR-MOT measures are computed from frame 1 to the end of each segment.}
  \label{fig:reconf_all}
\end{figure*}

A practical multi-camera deployment must remain robust when individual cameras become temporarily unavailable due to hardware faults, bandwidth constraints, or maintenance. To evaluate the PMV-GLMB tracker under such conditions, we design five segments with progressively reduced camera coverage, i.e., (1)~all cameras active, (2)~the first camera deactivated, (3)~75\% of cameras randomly active, (4)~odd-indexed cameras active, and (5)~even-indexed cameras active. The segments are applied sequentially within each sequence, so the tracker must adapt to the changing camera set in an online manner. Two operating setups are compared. In the without (w/o) re-configuration setup, all cameras remain active throughout the sequence and serve as the reference. In the  with (w/) re-configuration setup, cameras are switched on and off according to the five segments. The $\mathrm{OSPA}^{(2)}$ over time is shown in Fig.~\ref{fig:ospa_reconfig}, and the MOTA and IDF1 scores over each segment are reported in Fig.~\ref{fig:reconf_all}.

On CMC~1 and CMC~2, which have lower object density, the two setups yield essentially identical $\mathrm{OSPA}^{(2)}$ trajectories across segments~(1)-(4), with a small divergence appearing only on segment~(5), as confirmed by Fig.~\ref{fig:reconf_all}. The impact becomes visible from segment~(3) onward on CMC~3 and CMC~4, where the active cameras provide only partial scene coverage. Note that CMC has four cameras, so segments~(4) and (5) leave only two cameras active. On CMC~4, the loss is confined to localization. The MOTA falls from about $98\%$ to $93.1\%$ at segment~(5), while the IDF1 stays above $96\%$, so identities remain consistent even under halved coverage. On CMC~3 the degradation is stronger and reaches the identity level, with the IDF1 falling from $92.0\%$ in the reference to $70.4\%$ and the MOTA from $95.3\%$ to $85.7\%$ at segment~(5). CMC~5 is the most challenging case in absolute terms, retaining the lowest IDF1 and MOTA under re-configuration. Its IDF1 is already low in the reference setup at later segments due to the pose changes of the multi-state objects, and the $\mathrm{OSPA}^{(2)}$ curves in Fig.~\ref{fig:ospa_reconfig} diverge from segment~(2) onward. Fig.~\ref{fig:reconf_all} shows the IDF1 falling from $65.6\%$ to $57.6\%$ and the MOTA from $94.7\%$ to $85.3\%$ relative to the reference at segment~(5).

On the WT sequence with seven cameras, the two $\mathrm{OSPA}^{(2)}$ curves in Fig.~\ref{fig:ospa_reconfig} diverge gradually from segment~(2) onward, with the gap widening at each subsequent segment. Fig.~\ref{fig:reconf_all} shows that the MOTA of the w/ setup decreases from $41.9\%$ at segment~(1) to $34.3\%$ at segment~(5), while the reference rises to $58.7\%$, and the IDF1 falls from $61.4\%$ to $53.6\%$. The last two segments keep only three to four of the seven cameras on a crowded outdoor scene, which accounts for the widening gap. Overall, these results demonstrate that \textit{the PMV-GLMB tracker remains operational across a wide range of camera availability conditions without any training.}

\subsection{Special case: MV-MOT with 3D detection} \label{sec:3d}
\begin{figure*}
     \centering
     \begin{subfigure}[t]{.48\textwidth}
         \centering
         \includegraphics[width=\textwidth]{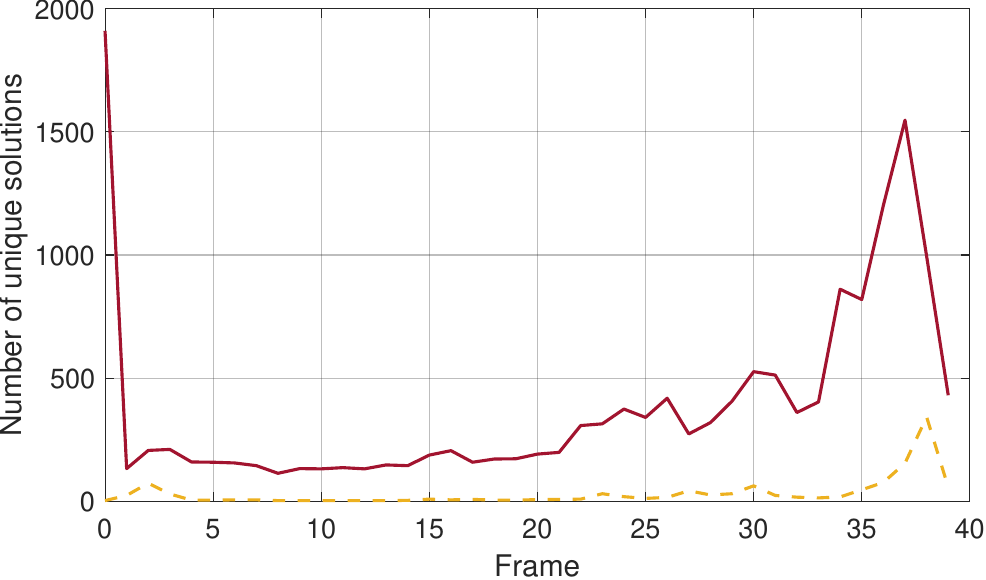}
         \caption{Mean $U_k$ of the PMV and Gibbs samplers are 392.4 and 29.6, respectively.}
         \label{fig:num_soln_WT_3D}
     \end{subfigure}
     \hfill
     \begin{subfigure}[t]{.465\textwidth}
         \centering
         \includegraphics[width=\textwidth]{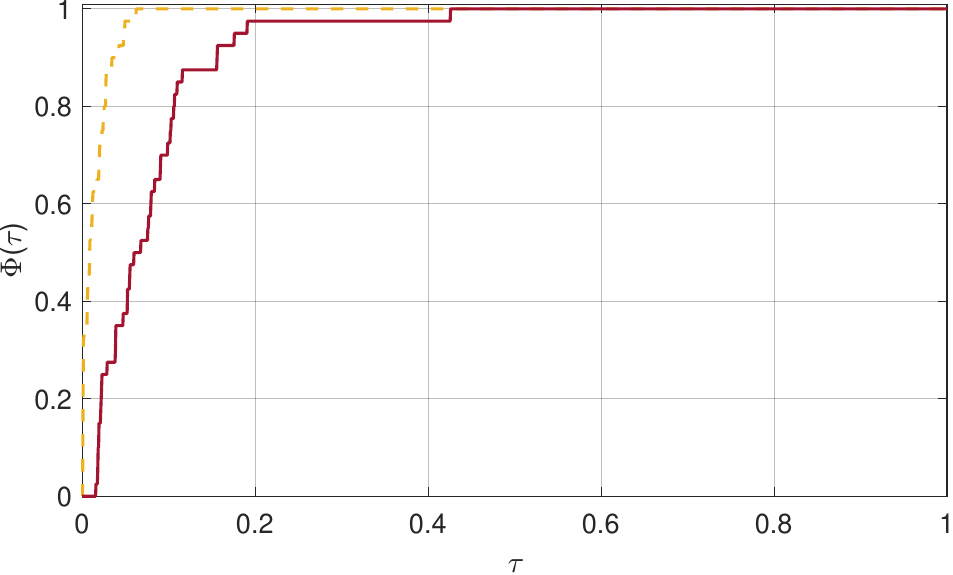}
         \caption{Mean $\bar{\beta}_k$ of the PMV and Gibbs samplers are 0.079 and 0.015, respectively.}
         \label{fig:div_WT_3D}
     \end{subfigure}
     \hfill
     \begin{subfigure}[t]{.5\textwidth}
         \centering
         \includegraphics[width=\textwidth]{figs/legend_1.pdf}
     \end{subfigure}
     \caption{Diversity of assignment solutions produced by the PMV and Gibbs~\cite{Vo2017} samplers in the single-view setting with the 3D fusion detections of 3DROM on WT. The total number of iterations per frame is $T=2{,}000$ for both samplers.}
    \label{fig:soln3d}
\end{figure*}

\begin{table*}
\centering
\caption{Tracking performance (in 2D ground-plane) on the last 40 frames of the WT dataset: (a) comparing our PMV-GLMB tracker with 2D monocular detectors, (b) trackers using fused ground-plane detections from the 3D detector, and (c) DL-based trackers. The symbols $^{**}$ and $^\dagger$ denote the PMV-GLMB tracker operating in the single-view setting and the SS-GLMB filter, respectively. The symbol $^{\ddagger}$ indicates results obtained by re-running the publicly available code of the respective methods and evaluating them under the same ground-plane and threshold. For probabilistic methods, reported values are the mean over 100 MC trials, with standard deviations in parentheses (for main criteria). The best results among all evaluated methods are shown in \textbf{bold}.}
\label{tab:WT_pef_ss}
\fontsize{7}{8}\selectfont
\setlength{\tabcolsep}{3.5pt}
\renewcommand{\arraystretch}{1.5}
\begin{tabular}{m{0.12\linewidth}m{0.1\linewidth}m{0.05\linewidth}m{0.05\linewidth}m{0.05\linewidth}m{0.05\linewidth}m{0.05\linewidth}m{0.05\linewidth}m{0.1\linewidth}m{0.1\linewidth}m{0.1\linewidth}} 
\toprule
Detector & Tracker & MT$\uparrow$ & PT$\downarrow$ & ML$\downarrow$ & FP$\downarrow$ & FN$\downarrow$ & IDs$\downarrow$ & MOTA$\uparrow$ & IDF1$\uparrow$ & OSPA$^{(2)}\!\downarrow$ \\
\hline 

\multicolumn{11}{l}{\textit{(a) Our MV tracker with monocular 2D detections}} \\ 
\hline
YOLO26 & Ours & 23 & 9 & 9 & 33 & 179 & 11 & 76.5 (2.26) & 84.6 (1.95) & 0.54 (0.02) \\ 

CSTrack & Ours & 24 & 9 & 8 & 127 & 150 & 10 & 69.8 (2.20) & 81.5 (1.60) & 0.55 (0.02) \\

FairMOT & Ours & 25 & 11 & 5 & 85 & 148 & 10 & 74.5 (1.80) & 84.9 (1.63) & 0.51 (0.02) \\
\hline 

\multicolumn{11}{l}{\textit{(b) Trackers using fused ground-plane detections}} \\ 
\hline
\multirow{5}{0.12\linewidth}{3DROM} & Ours$^{**}$ & 33 & 6 & \textbf{2} & 34 & \textbf{45} & \textbf{3} & \textbf{91.4 (0.16)} & \textbf{95.3 (0.21)} & \textbf{0.31 (0.01)} \\

 & GLMB$^\dagger$~\cite{Vo2017} & 32 & 7 & \textbf{2} & \textbf{22} & 62 & 15 & 89.6 (0.99) & 92.0 (2.31) & 0.41 (0.02) \\

 & MHT~\cite{Samuel1999} & 14 & 11 & 16 & 33 & 332 & 21 & 59.5 & 66.4 & 0.74 \\

 & JPDA~\cite{Samuel1999} & 29 & 7 & 5 & 107 & 112 & 22 & 74.7 & 75.9 & 0.62 \\

 & GNN~\cite{Samuel1999} & 28 & 7 & 6 & 162 & 109 & 40 & 67.3 & 68.9 & 0.73 \\
\hline 

\multicolumn{11}{l}{\textit{(c) DL-based trackers}} \\ 
\hline 
MVDeTr~\cite{Hou2021} & ReST~\cite{Cheng2023}$^{\ddagger}$ & \textbf{36} & \textbf{3} & \textbf{2} & 75 & 54 & 29 & 83.4 & 85.9 & 0.67 \\

\multicolumn{2}{m{\dimexpr 0.22\linewidth + 2\tabcolsep + \arrayrulewidth \relax}}{EarlyBird~\cite{Teepe2024a}$^{\ddagger}$} & 34 & 5 & \textbf{2} & 42 & 63 & 6 & 88.3 & 92.8 & 0.37 \\  

\multicolumn{2}{>{}m{\dimexpr 0.22\linewidth + 2\tabcolsep + \arrayrulewidth \relax}}{TrackTacular~\cite{Teepe2024b}$^{\ddagger}$} & 34 & 5 & \textbf{2} & 31 & 57 & 7 & 90.0 & 94.5 & 0.33 \\

\bottomrule
\end{tabular}
\end{table*}

The previous subsections evaluated PMV with 2D monocular detectors that produce per-camera bounding boxes. In this subsection, we consider a special case where the multi-camera system is treated as a single effective sensor and the PMV sampler is used in place of the standard Gibbs sampler in the single-sensor GLMB (SS-GLMB) filter~\cite{Vo2017}.

\subsubsection{Parameter settings and a 3D detector} 

We use 3DROM~\cite{Qiu2022}, which aggregates information from all cameras and directly produces object positions, $[z_x, z_y]$, on the 2D ground-plane. From the tracker's perspective, the 3DROM output is a single-sensor measurement set, i.e., the special case $V = 1$, and the PMV-GLMB tracker operates in the single-view setting. Evaluated with a Euclidean distance threshold of $1$~meter, 3DROM attains a \textbf{MODA} of $90.3$, a \textbf{MODP} of $88.1$, a \textbf{Precision} of $97.9$, and a \textbf{Recall} of $92.3$ on WT, substantially higher than the corresponding scores of the 2D monocular detectors in Table~\ref{tab:detector}. The fused detections thus provide the tracker with considerably higher-quality measurements than any monocular configuration. This significant improvement stems from the fact that the detector is trained directly on the WT dataset. Note that, unlike the camera factorization of Eq.~\eqref{eq:new_w_factor}, the relaxation of $\boldsymbol{1}_\Gamma$ in Step~1 remains in force in the single-view setting (see Remark~\ref{rem:ledger} in Appendix~A.3).

Since the measurements are now 2D ground-plane coordinates, the multi-object dynamic model follows the standard linear Gaussian constant velocity model of~\cite{Vo2014}. The kinematic state of each object comprises the planar position and velocity. The measurements are noisy observations of the planar position, and the standard deviations of the process and measurement noise are set to $0.15$~m/s$^2$ and $0.1$~m, respectively. The PMV parameters are kept identical to those in Section~\ref{sec:2d}. Since all 3D models are trained on 90\% of the WT dataset, evaluation is only performed on the last 40 frames (10\% of the sequence).

We benchmark the proposed tracker versus three groups of methods in Table~\ref{tab:WT_pef_ss}. Part (a) reports our PMV-GLMB tracker with 2D monocular detectors as a reference. Part (b) compares trackers operating on the fused 3DROM detections, i.e., the SS-GLMB filter~\cite{Vo2017} and the classical MHT, JPDA, and global nearest-neighbor (GNN) trackers~\cite{Samuel1999}. Part (c) contains three SOTA DL-based MV-MOT methods, i.e., ReST~\cite{Cheng2023}, EarlyBird~\cite{Teepe2024a}, and TrackTacular~\cite{Teepe2024b}. All these methods retain their default settings, and the results of the DL-based trackers are obtained by re-running their publicly available code and evaluating them under the same ground-plane and distance threshold.

\subsubsection{Tracking performance}

Part (a) of Table~\ref{tab:WT_pef_ss} shows that our MV tracker attains considerably higher scores on the last 40 frames than on the full sequence (i.e., Table~\ref{tab:WT_pef}), e.g., the MOTA with YOLO26 increases from $55.3\%$ to $76.5\%$ and the IDF1 with FairMOT from $70.4\%$ to $84.9\%$, indicating that this segment is less challenging than the sequence as a whole. With the fused 3DROM detections in part (b), the PMV-GLMB tracker reaches a MOTA of $91.4\%$, an IDF1 of $95.3\%$, and an $\mathrm{OSPA}^{(2)}$ of $0.31$, exceeding the best monocular results in part (a) by $14.9\%$ in MOTA (vs.\ YOLO26) and $10.4\%$ in IDF1 (vs.\ FairMOT). In comparison to the SS-GLMB filter~\cite{Vo2017}, PMV improves MOTA by $1.8\%$, IDF1 by $3.3\%$, and $\mathrm{OSPA}^{(2)}$ by $0.1$, while reducing FN from $62$ to $45$ and IDs from $15$ to $3$, at the cost of a slightly higher FP. Compared with the classical MHT, JPDA, and GNN trackers~\cite{Samuel1999}, PMV outperforms these methods by a wide margin on all performance criteria, with MOTA gains of $16$-$32\%$ and IDF1 gains of $19$-$29\%$. The significantly higher performance of the 3DROM detector reported above is partly responsible for the strong results of the LRFS-based trackers in part (b) over part (a). Detection quality alone is not sufficient, as MHT, JPDA, and GNN still fall below the best monocular configuration of part~(a) despite receiving the same input. These results indicate that the gains in part (b) stem from both the fused detections and the LRFS multi-component structure combined with the diverse data association of~PMV.

Among the DL-based trackers in part (c), the PMV-GLMB tracker also achieves the best overall performance, outperforming ReST by $8\%$ in MOTA and $9.4\%$ in IDF1, EarlyBird by $3.1\%$ and $2.5\%$, and TrackTacular by $1.4\%$ and $0.8\%$. The PMV-GLMB tracker further yields the lowest IDs of $3$ and FN of $45$ among all methods in the table. Importantly, whereas ReST, EarlyBird, and TrackTacular each require labeled data, these results are obtained \textit{without any tracking training on the target sequences}.

\subsubsection{Assignment diversity analysis}

We repeat the latter diversity analysis of Subsection~\ref{sec:3d_div} in the single-view setting, comparing PMV with the Gibbs sampler of~\cite{Vo2017} on WT with the 3DROM detections, where both approaches run with the same budget of $T = 2{,}000$ iterations per frame. As shown in Fig.~\ref{fig:soln3d}, the gap between the two approaches is even more pronounced than in the MV experiments. The mean $U_k$ of PMV is $392.4$ against $29.6$ for Gibbs, i.e., more than $13$ times higher (Fig.~\ref{fig:num_soln_WT_3D}), and the mean $\bar{\beta}_k$ of PMV is $0.079$ against $0.015$, approximately $5.3$ times larger (Fig.~\ref{fig:div_WT_3D}), indicating that the additional solutions generated by PMV are substantially dissimilar rather than near duplicates. Since the SS-GLMB filter in part (b) of Table~\ref{tab:WT_pef_ss} relies on this Gibbs sampler for data association, the diversity gap is consistent with the IDF1 and $\mathrm{OSPA}^{(2)}$ gains of PMV over GLMB reported above.

\section{Conclusion} \label{sec:concl}

This paper has presented the parallelizable multi-view generalized labeled multi-Bernoulli (PMV-GLMB) filter. PMV-GLMB decouples object existence from measurement assignment through a parallelizable object existence sampler with closed-form parameters. Conditioned on each drawn existence set, the assignment problem separates into per-camera LAPs, which a dual-mode sampler solves in parallel to produce significant and diverse assignment solutions. On two public MV-MOT benchmarks, PMV-GLMB improves tracking accuracy and runtime over the LRFS-based baselines with SOTA 2D detectors, matches or exceeds recent DL-based methods with a 3D detector, and remains operational under online camera re-configuration.

\printcredits

\bibliographystyle{model1-num-names}
\bibliography{library}

\appendix

\setcounter{equation}{0}
\renewcommand{\theequation}{A.\arabic{equation}}

\section*{Appendix A. Proof of Proposition~\ref{prop:existence}}

This appendix proves Proposition~\ref{prop:existence}. The identity follows from the relaxation of the positive one-to-one constraint $\boldsymbol{1}_\Gamma$ of Eq.~\eqref{eq:pi_hat}, and Appendix~A.3 records what that relaxation changes and what it preserves.

\subsection*{Appendix A.1. Preliminaries}

All notation is that of Section~\ref{sec:proposed}. Fix a parent component $\xi_-$, enumerate $\mathcal{L}(\xi_-)\uplus\mathbb{B}=\{\ell_{1:P}\}$ as in Subsection~\ref{sec:problem}, and recall from Subsection~\ref{subsec:step1} that $\tilde\Gamma$ collects all arrays of the form Eq.~\eqref{eq:output}, with $\Gamma_{\xi_-}\subseteq\tilde\Gamma$ its feasible subset. As in Eq.~\eqref{eq:output}, an array $\tilde\gamma\in\tilde\Gamma$ is identified throughout with the tuple of its rows $\bigl(\tilde\gamma(\ell_1),\dots,\tilde\gamma(\ell_P)\bigr)$, so that a sum over $\tilde\Gamma$ is a sum over $P$ unconstrained row choices. The space $\tilde\Gamma$ drops the coupling between those rows. Written out, the positive one-to-one property of Subsection~\ref{ss:obs-model} reads
\begin{equation}
    \label{eq:oneone}
    \boldsymbol{1}_\Gamma[\gamma]=\prod_{s=1}^{V}\prod_{j^{(s)}=1}^{M^{(s)}}
    \boldsymbol{1}\Bigl[\;\bigl|\{n:\gamma^{(s)}(\ell_n)=j^{(s)}\}\bigr|\leq1\Bigr],
\end{equation}
and each factor of Eq.~\eqref{eq:oneone} reads all $P$ rows at once.

Collecting the per-label factors of the relaxed weight Eq.~\eqref{eq:relaxed_w} gives the row weight
\begin{equation}
    \label{eq:rowweight}
    \hat\eta_{Z}^{(\xi_-,\ell_n)}(j) \triangleq
    \begin{cases}
        1-\bar r_n, & j=-1_V,\\[2pt]
        \bar r_n\prod_{s=1}^{V}
          \vartheta_{s}^{(\xi_-,\ell_n)}\bigl(j^{(s)}\bigr),
          & j\ \neq -1_V,
    \end{cases}
\end{equation}
with $\bar r_n=r^{(\xi_-)}(\ell_n)$ as in Subsection~\ref{subsec:step1}, so that
\begin{equation}
    \label{eq:rowfact}
    \hat{\omega}_{Z}^{(\xi_-,\tilde\gamma)}
    =\prod_{n=1}^{P}\hat\eta_{Z}^{(\xi_-,\ell_n)}
    \bigl(\tilde\gamma(\ell_n)\bigr),
    \qquad \tilde\gamma\in\tilde\Gamma.
\end{equation}
Eq.~\eqref{eq:rowweight} names the two per-label cases already displayed in Eq.~\eqref{eq:relaxed_w}, and Eq.~\eqref{eq:rowfact} restates Eq.~\eqref{eq:relaxed_w} as a product over rows. Relative to the exact weight Eq.~\eqref{eq:new_w}, it differs in two respects, i.e., the camera factorization made in Eq.~\eqref{eq:new_w_factor}, and the deletion of $\boldsymbol{1}_\Gamma$.

Throughout, $\hat{\omega}_{Z}^{(\xi_-)}(L)$ is the relaxed JEP of Eq.~\eqref{eq:relaxed_jep} and $D_{n}^{(s)}$ is the per-camera factor of Eq.~\eqref{eq:delta_def}. We assume $P_{D}^{(s)}<1$ and $\kappa^{(s)}(z)>0$ for every $z\in Z^{(s)}$. Both assumptions are needed for step~(iv), and the second is already required for Eq.~\eqref{eq:ss_obs} to be well defined.

The factorization below rests on the distributive law alone. For finite non-empty sets $\mathcal{D}_1,\dots,\mathcal{D}_m$ and functions $f_i:\mathcal{D}_i\to\mathbb{R}$,
\begin{equation}
    \label{eq:distlaw}
    \sum_{j_1\in\mathcal{D}_1}\!\!\cdots\!\!\sum_{j_m\in\mathcal{D}_m}\;
    \prod_{i=1}^{m}f_i(j_i)
    =\prod_{i=1}^{m}\Biggl(\sum_{j\in\mathcal{D}_i}f_i(j)\Biggr).
\end{equation}
Eq.~\eqref{eq:distlaw} requires the index set to be the full product $\mathcal{D}_1\times\cdots\times\mathcal{D}_m$, with the $i$-th factor of the summand depending on $j_i$ alone. The relaxation supplies the first of these requirements, as step~(i) shows.

\subsection*{Appendix A.2. Proof} 

\begin{proof}
    \textit{(i) The existence set fixes a product index set.} Fix $L\subseteq\mathcal{L}(\xi_-)\uplus\mathbb{B}$. A row of $\tilde\gamma$ equals $-1_V$ precisely when its label is absent from $\mathcal{L}(\tilde\gamma)$, and is otherwise unconstrained on $\tilde\Gamma$, so
    \begin{equation}
        \label{eq:prodset}
        \bigl\{\tilde\gamma\in\tilde\Gamma:\mathcal{L}(\tilde\gamma)=L\bigr\}
        =\mathcal{D}_1^{L}\times\cdots\times\mathcal{D}_P^{L},
    \end{equation}
    where $\mathcal{D}_n^{L}=\Upsilon^{(1:V)}$ for $\ell_n\in L$ and $\mathcal{D}_n^{L}=-1_V$ otherwise. The relaxation is indispensable at this step, since the constraint Eq.~\eqref{eq:oneone} blocks it. A product set is closed under exchanging rows between two of its members, whereas the feasible set is not. Take $P=2$, $V=1$, $M^{(1)}=1$ and $L=\{\ell_1,\ell_2\}$, and write an array as $\bigl(\gamma^{(1)}(\ell_1),\gamma^{(1)}(\ell_2)\bigr)$. The feasible arrays are then $(0,0)$, $(0,1)$ and $(1,0)$. Closure would require both exchanges of $(0,1)$ and $(1,0)$, namely $(0,0)$ and $(1,1)$. The first is feasible, whereas the second assigns measurement~1 to both labels and is not. Hence $\{\gamma\in\Gamma_{\xi_-}:\mathcal{L}(\gamma)=L\}$ is in general not a product set.
    
    \textit{(ii) The labels decouple.} Unfold the definition Eq.~\eqref{eq:relaxed_jep}. The Kronecker delta $\delta_{\mathcal{L}(\tilde\gamma)}[L]$ equals one on the arrays listed in Eq.~\eqref{eq:prodset} and zero elsewhere, so it deletes from the sum every array whose existence set differs from $L$ and leaves the surviving terms unweighted. Substituting Eq.~\eqref{eq:rowfact} for the summand and writing $j_n$ for the $n$-th row $\tilde\gamma(\ell_n)$ gives
    \begin{equation}
        \label{eq:labelfact}
        \begin{split}
            \hat{\omega}_{Z}^{(\xi_-)}(L)
            &=\!\!\sum_{j_1\in\mathcal{D}_1^{L}}\!\!\cdots\!\!\sum_{j_P\in\mathcal{D}_P^{L}}
            \;\prod_{n=1}^{P}\hat\eta_{Z}^{(\xi_-,\ell_n)}(j_n)\\
            &=\prod_{n=1}^{P}\;\sum_{j\in\mathcal{D}_n^{L}}
            \hat\eta_{Z}^{(\xi_-,\ell_n)}(j)\\
            &=\!\!\prod_{n:\,\ell_n\notin L}\!\!\bigl(1-\bar r_n\bigr)
            \times\prod_{n:\,\ell_n\in L}\;\sum_{j\in\Upsilon^{(1:V)}}\!\!\!
            \hat\eta_{Z}^{(\xi_-,\ell_n)}(j).
        \end{split}
    \end{equation}
    The first equality is Eq.~\eqref{eq:prodset}. The surviving arrays are exactly the tuples $(j_1,\dots,j_P)$ with $j_n\in\mathcal{D}_n^{L}$, so the single sum over $\tilde\Gamma$ becomes $P$ nested sums, one per row. The second equality is Eq.~\eqref{eq:distlaw} over that product, the $n$-th factor of the summand depending on $j_n$ alone by Eq.~\eqref{eq:rowfact}. The third equality splits the $P$ factors by cases. For $\ell_n\notin L$ the index set is the singleton $-1_V$, which the first branch of Eq.~\eqref{eq:rowweight} evaluates as $1-\bar r_n$. For $\ell_n\in L$ the index set is $\Upsilon^{(1:V)}$, and step~(iii) evaluates that sum.
    
    \textit{(iii) The cameras decouple within a row.} On $\Upsilon^{(1:V)}=\prod_{s}\{0:M^{(s)}\}$, Eq.~\eqref{eq:distlaw} applies again, now over the $V$ cameras, since a label may take any combination of per-camera indices, misdetection included, and nothing links its entries across cameras. The element $-1_V$ had to be split off first in Eq.~\eqref{eq:rowweight}, since non-existence holds at every camera or at none, so for $V\geq2$ the row alphabet $-1_V\uplus\Upsilon^{(1:V)}$ is not itself a Cartesian product across the cameras. That single non-product element is the coupling identified in Subsection~\ref{subsec:decoupling-factor}. Eq.~\eqref{eq:rowweight} and the definition Eq.~\eqref{eq:delta_def} therefore give
    \begin{equation}
        \label{eq:colsum}
        \sum_{j\in\Upsilon^{(1:V)}}\hat\eta_{Z}^{(\xi_-,\ell_n)}(j)
        =\bar r_n\prod_{s=1}^{V}\bigl(1-D_{n}^{(s)}\bigr).
    \end{equation}
    
    \textit{(iv) The factors of $C^{(\xi_-)}$ are positive and finite.} Write $C_n \triangleq 1-\bar r_n+\bar r_n\prod_{s=1}^{V}(1-D_{n}^{(s)})$ for the $n$-th factor of $C^{(\xi_-)}$ in Eq.~\eqref{eq:norm_const}. If $\bar r_n=0$, the branch $j\neq-1_V$ of Eq.~\eqref{eq:rowweight} vanishes and $C_n=1$, so take $\bar r_n>0$. For $\ell_n\in\mathcal{L}(\xi_-)$ this makes $\bar P_{S}^{(\xi_-)}(\ell_n)>0$, so that the denominator of Eq.~\eqref{eq:single_pred_density} is non-zero. The predicted density $\bar{p}^{(\xi_-)}(\cdot,\ell_n)$ of Eq.~\eqref{eq:single_pred_density} is a probability density. It is the birth density $f_B(\cdot,\ell_n)$ for $\ell_n\in\mathbb{B}$, and for $\ell_n\in\mathcal{L}(\xi_-)$ its numerator is divided by its own mass $\bar P_{S}^{(\xi_-)}(\ell_n)$ of Eq.~\eqref{eq:pbar_S}. Hence $\langle 1,\, \bar{p}^{(\xi_-)}(\cdot,\ell_n) \rangle=1$, and by Eq.~\eqref{eq:ss_obs} the $j^{(s)}=0$ term of Eq.~\eqref{eq:delta_def} is $\vartheta_{s}^{(\xi_-,\ell_n)}(0) = \langle 1-P_{D}^{(s)}(\cdot,\ell_n),\, \bar{p}^{(\xi_-)}(\cdot,\ell_n) \rangle>0$ under the standing assumption that this misdetection probability is positive, which reduces to $1-P_{D}^{(s)}$ under the state-independent $P_{D}^{(s)}$ assumed in Remark~\ref{rem:bernoulli}. The remaining terms are non-negative, since $\bar{p}^{(\xi_-)}\geq0$ and $g^{(s)}\geq0$ are a density and a likelihood and $\kappa^{(s)}>0$, and each is finite, since $g^{(s)}(z_{j^{(s)}}|\cdot,\ell_n)$ is bounded above by its peak value in Eq.~\eqref{eq:ss-llh}. Eq.~\eqref{eq:delta_def} therefore gives
    \begin{equation}
        \label{eq:deltabound}
        0 <
        \langle 1-P_{D}^{(s)}(\cdot,\ell_n),\, \bar{p}^{(\xi_-)}(\cdot,\ell_n) \rangle
        \leq 1-D_{n}^{(s)}<\infty .
    \end{equation}
    The left inequality becomes an equality when camera $s$ returns no measurements. Thus $0<C_n<\infty$ for every $n$, and $0<C^{(\xi_-)}<\infty$ as claimed in Eq.~\eqref{eq:norm_const}. Note that Eq.~\eqref{eq:deltabound} does not bound $1-D_{n}^{(s)}$ above by one. The detection terms may make $1-D_{n}^{(s)}>1$, in which case $D_{n}^{(s)}<0$, which is harmless here. Since $\bar r_n\leq1$ gives $\bar r_n\prod_{s}(1-D_{n}^{(s)})\leq C_n$, Eq.~\eqref{eq:r_product} also returns $r_{n,Z}^{(V)}\in[0,1]$, so the right-hand side of Eq.~\eqref{eq:sum_jep_marginal} is a probability mass function on the subsets of $\mathcal{L}(\xi_-)\uplus\mathbb{B}$.
    
    \textit{(v) Normalization.} 
    Summing Eq.~\eqref{eq:rowfact} over all of $\tilde\Gamma$ applies Eq.~\eqref{eq:distlaw} a third time, as in step~(ii) with $\mathcal{D}_n^{L}$ replaced by the full row alphabet $-1_V\uplus\Upsilon^{(1:V)}$. Eqs.~\eqref{eq:rowweight} and~\eqref{eq:colsum} give
    \begin{equation}
        \label{eq:cnfinal}
        \sum_{\tilde\gamma\in\tilde\Gamma}
        \hat{\omega}_{Z}^{(\xi_-,\tilde\gamma)}=\prod_{n=1}^{P}C_n=C^{(\xi_-)},
    \end{equation}
    which is the second equality of Eq.~\eqref{eq:norm_const}. Eq.~\eqref{eq:r_product} now reads $r_{n,Z}^{(V)}=\bar r_n\prod_{s}(1-D_{n}^{(s)})/C_n$, whence $1-r_{n,Z}^{(V)}=(1-\bar r_n)/C_n$. Substituting Eq.~\eqref{eq:colsum} into Eq.~\eqref{eq:labelfact} and dividing by $C^{(\xi_-)}=\prod_{n}C_n$, which is non-zero and finite by step~(iv), yields Eq.~\eqref{eq:sum_jep_marginal}. Since $C^{(\xi_-)}$ is a product over all $P$ labels, it carries no dependence on $L$.
\end{proof}

\subsection*{Appendix A.3. Consequences}

Taking Eq.~\eqref{eq:eta_factor} as the reference proposal, the constraint Eq.~\eqref{eq:oneone} is the only structural respect in which Step~1 departs from that proposal. The remaining departure is the numerical clipping of Eq.~\eqref{eq:r_clip} discussed in Remark~\ref{rem:coverage}. The weight carried by each generated component is unaffected in either case, since Eq.~\eqref{eq:update_glmb} applies it exactly.

\begin{remark}[Relation to the multi-sensor Bernoulli filter]
\label{rem:bernoulli}
    Eq.~\eqref{eq:delta_def} coincides with the single-camera update factor of the multi-sensor Bernoulli filter~\cite{Vo2012,Ristic2013} when that filter's density is fixed at the predicted density $\bar{p}^{(\xi_-)}$. Writing Eq.~\eqref{eq:vartheta} out with Eq.~\eqref{eq:ss_obs} and using $\langle 1,\, \bar{p}^{(\xi_-)}(\cdot,\ell_n) \rangle=1$~gives
    \begin{adjustwidth}{-0.5cm}{0cm}
    \begin{equation}
        \label{eq:full_delta}
        D_{n}^{(s)}\!=\!P_D^{(s)} \left( 1\!-\!\sum_{j^{(s)}=1}^{M^{(s)}} \frac{\langle \bar{p}^{(\xi_-)}(\cdot, \ell_n), g^{(s)}(z_{j^{(s)}} | \cdot, \ell_n) \rangle}{\kappa^{(s)}(z_{j^{(s)}})} \right),
    \end{equation}
    \end{adjustwidth}
    where $\kappa^{(s)}(z_{j^{(s)}}) = \lambda_c^{(s)} c^{(s)}(z_{j^{(s)}})$ with rate $\lambda_c^{(s)}$ and attribute density $c^{(s)}$, and where a state-independent detection probability $P_D^{(s)}$ is assumed for clarity. For a state-dependent $P_D^{(s)}$, Eq.~\eqref{eq:delta_def} is unchanged and Eq.~\eqref{eq:full_delta} holds with $P_{D}^{(s)}$ replaced by $\langle P_{D}^{(s)}(\cdot,\ell_n),\, \bar{p}^{(\xi_-)}(\cdot,\ell_n) \rangle$ in the misdetection term and $P_{D}^{(s)}g^{(s)}$ by $\langle P_{D}^{(s)}(\cdot,\ell_n)g^{(s)}(z_{j^{(s)}}|\cdot,\ell_n),\, \bar{p}^{(\xi_-)}(\cdot,\ell_n) \rangle$ in the detection terms, which is the general form of~\cite{Ristic2013}. That update propagates the existence probability by the recursion
    \begin{equation}
        \label{eq:r_update}
        r_{n,Z}^{(s)} = \frac{(1 - D_{n}^{(s)}) \, r_{n,Z}^{(s-1)}}{1 - r_{n,Z}^{(s-1)} \, D_{n}^{(s)}}, \quad s = 1, \ldots, V,
    \end{equation}
    initialized at $r_{n,Z}^{(0)}=\bar r_n$. Eq.~\eqref{eq:r_update} is multiplicative in the odds $r/(1-r)$, and telescopes over the $V$ cameras to Eq.~\eqref{eq:r_product}. That equation is therefore the closed form of Eq.~\eqref{eq:r_update} under the same evaluation of $D_{n}^{(s)}$, and Proposition~\ref{prop:existence} reaches it without the recursion.
    
    The sequential form carries two costs that Eq.~\eqref{eq:delta_def} avoids. Its $D_{n}^{(s)}$ is evaluated at the density carried forward from camera $s-1$ by the attribute update
    \begin{adjustwidth}{-0.2cm}{0cm}
    \small
    \begin{equation}
        \label{eq:full_bernoulli}
        p^{(s)}(x, \ell_n)\!=\!\frac{1\!-\!P_D^{(s)}\!+\!P_D^{(s)} \sum_{j^{(s)}=1}^{M^{(s)}} \frac{g^{(s)}(z_{j^{(s)}} | x, \ell_n)}{\kappa^{(s)}(z_{j^{(s)}})}}{1 - D_{n}^{(s)}} \, p^{(s-1)}(x, \ell_n),
    \end{equation}
    \end{adjustwidth}
    whose number of mixture components grows multiplicatively across the $V$ cameras, and which forces the cameras to be processed in order. Since Eq.~\eqref{eq:vartheta} is an inner product against $\bar{p}^{(\xi_-)}$ by construction, Eq.~\eqref{eq:full_bernoulli} never enters and the $V$ factors of Eq.~\eqref{eq:delta_def} are mutually independent.
\end{remark}

\begin{remark}[Relation to the exact component weight]
\label{rem:ledger}
    The proposal $\tilde\pi$ of Eq.~\eqref{eq:I_gamma_conditional} decides which components $(\xi_-,\gamma)$ are generated. The weight each generated component carries in the filtering density is the exact $w^{(\xi_-)}\omega_{Z}^{(\xi_-,\gamma)}$ of Eq.~\eqref{eq:update_glmb}, so the proposal is judged by whether it concentrates on components of large weight and leaves none of them unreachable.
    
    The position of the relaxed weight relative to that target has two parts. Eq.~\eqref{eq:eta_factor} differs from Eq.~\eqref{eq:pi_exact} only in the factorization of the joint camera likelihood factor across cameras, which is an identity when $V=1$, as noted in Subsection~\ref{sec:gibbs}. Step~1 then differs from Eq.~\eqref{eq:eta_factor} in the single respect that $\boldsymbol{1}_\Gamma$ is relaxed. This concerns labels rather than cameras. Setting $V=1$ in Eq.~\eqref{eq:oneone} leaves $\prod_{j^{(1)}=1}^{M^{(1)}}\boldsymbol{1}[\,|\{n:\gamma^{(1)}(\ell_n)=j^{(1)}\}|\leq1]$, the two-dimensional assignment constraint of single-view MOT, which still couples all $P$ rows, so the relaxation remains in force at $V=1$.
    
    The predicted density $\bar{p}^{(\xi_-)}$ adds nothing to this account. Every camera factor of Eq.~\eqref{eq:eta_factor} is evaluated at $\bar{p}^{(\xi_-)}$ by construction, since Eq.~\eqref{eq:vartheta} is an inner product against $\bar{p}^{(\xi_-)}$ and Eq.~\eqref{eq:single_pred_density} depends on $p_{-}^{(\xi_-)}$ alone. The mixture growth and the sequential inter-camera dependence of Remark~\ref{rem:bernoulli} are properties of the multi-sensor Bernoulli recursion~\cite{Vo2012,Ristic2013} rather than of Eq.~\eqref{eq:eta_factor}, so they motivate the choice of proposal instead of a substitution inside it.
\end{remark}

\begin{remark}[Coverage and feasibility]
\label{rem:coverage}
    Two properties bear on the use of the relaxed weight as a proposal for the significant region. Its support is full. The clipping of Eq.~\eqref{eq:r_clip} keeps $\tilde r_n\in(0,1)$ whenever $0<P_{B}(\ell_n)<1$, so by Eq.~\eqref{eq:tildepi_Lgamma} every $L\subseteq\mathcal{L}(\xi_-)\uplus\mathbb{B}$ receives positive probability and no existence set of positive weight is unreachable. That clipping is applied after Eq.~\eqref{eq:r_product}, so Proposition~\ref{prop:existence} is exact for $r_{n,Z}^{(V)}$ rather than for its clipped value $\tilde{r}_n = r_{Z}^{(\xi_-)}(\ell_n)$. The two agree except within $\sigma$ of the endpoints and, for new-entry labels, above the cap $P_{B}(\ell_n)$ imposed in Step~1a. Feasibility is enforced downstream. The constraint $\gamma^{(s)}\in\Gamma^{(s)}(L)$ of Eq.~\eqref{eq:feasible_set} is imposed per camera in Step~2, so every assignment returned by Alg.~\ref{alg:pmv} satisfies the positive one-to-one property even though the relaxed weight places mass on arrays that violate~it.
    
    The relaxation changes how mass is distributed over reachable existence sets rather than which sets are reachable. Under Eq.~\eqref{eq:oneone} the exact weight vanishes on assignments that reuse a measurement, so labels competing for the same measurement are negatively dependent under it, whereas they are independent by Proposition~\ref{prop:existence}. With two labels, one camera and one measurement, for instance, the exact weight excludes both labels existing in the limit $P_{D}^{(1)}\to1$, while the relaxed weight assigns that event probability $r_{1,Z}^{(1)}r_{2,Z}^{(1)}$. The diversity of the component set that Step~1 and Step~2 produce together is measured in Subsection~\ref{sec:3d_div}. At $V=1$ this treatment of the constraint is one respect in which Step~1 differs from the Gibbs sampler of~\cite{Vo2017}, the baseline of Subsection~\ref{sec:3d}.
\end{remark}

\end{document}